\documentclass[11pt,letterpaper]{article}
\usepackage[utf8]{inputenc}
\usepackage[T1]{fontenc}
\usepackage{amsmath,amssymb,amsthm}
\usepackage[margin=1in,paper=letterpaper]{geometry}
\usepackage{enumitem}
\usepackage{caption}
\usepackage[style=alphabetic,natbib=true, mincitenames=1, maxcitenames=2, minbibnames=20, maxbibnames=20, minalphanames=3, maxalphanames=4]{biblatex}
\AtEveryBibitem{%
  \iffieldundef{doi}
    {}
    {\clearfield{url}%
     \clearfield{urlyear}%
     \clearfield{eprint}}}

\usepackage{hyperref}
\usepackage{tikz}
\usetikzlibrary{arrows.meta,calc,positioning}
\usepackage{titling}
\usepackage{authblk}
\usepackage{algorithm}
\usepackage[noend]{algpseudocode}
\usepackage{mathtools}

\usepackage[nameinlink]{cleveref}
\usepackage{xspace}
\usepackage{microtype}
\usepackage{xurl}
\usepackage{thm-restate} %

\newtheorem{theorem}{Theorem}%
\newtheorem{lemma}{Lemma}[section]
\newtheorem{corollary}[lemma]{Corollary}
\theoremstyle{definition}
\newtheorem{definition}[lemma]{Definition}
\newtheorem{remark}[lemma]{Remark}

\DeclarePairedDelimiter{\abs}{\lvert}{\rvert}

\renewcommand{\cite}[1]{\citet*{#1}}

\newcommand{\N}{\ensuremath{\mathbb{N}}\xspace}
\renewcommand{\epsilon}{\ensuremath{\varepsilon}\xspace}
\newcommand{\eps}{\ensuremath{\epsilon}\xspace}

\newcommand{\graph}{\ensuremath{G}\xspace}
\newcommand{\vertex}{\ensuremath{v}\xspace}
\newcommand{\vertextwo}{\ensuremath{w}\xspace}
\newcommand{\vertices}{\ensuremath{V}\xspace}
\newcommand{\numVertices}{\ensuremath{n}\xspace}
\newcommand{\edge}{\ensuremath{e}\xspace}
\newcommand{\edges}{\ensuremath{E}\xspace}
\newcommand{\numEdges}{\ensuremath{m}\xspace}
\newcommand{\subvertices}{\ensuremath{U}\xspace}
\newcommand{\distance}{\ensuremath{d}\xspace}
\newcommand{\colors}{\ensuremath{C}\xspace}
\newcommand{\coloring}{\ensuremath{\mathcal{C}}\xspace}
\newcommand{\numColors}{\ensuremath{k}\xspace}
\newcommand{\clist}{\ensuremath{L}\xspace}
\newcommand{\clists}{\ensuremath{\mathcal{L}}\xspace}
\newcommand{\rest}[2]{\ensuremath{{#1}^{#2}}\xspace}
\newcommand{\mindeg}{\ensuremath{\delta}\xspace}
\newcommand{\maxdeg}{\ensuremath{\Delta}\xspace}

\newcommand{\code}{\ensuremath{\mathfrak{C}}\xspace}
\newcommand{\colcode}{\ensuremath{\code(\graph, \clists)}\xspace}
\newcommand{\alphabet}{\ensuremath{\Sigma}\xspace}
\newcommand{\alphabetSize}{\ensuremath{\sigma}\xspace}
\newcommand{\word}{\ensuremath{s}\xspace} %
\newcommand{\nogood}[1]{\ensuremath{\word_{#1}}\xspace}

\newcommand{\col}{\ensuremath{\textup{\textsc{Coloring}}}\xspace}
\newcommand{\tcol}{\ensuremath{\textup{3-\col}}\xspace}
\newcommand{\ltcol}{\ensuremath{\textup{\textsc{List}-3-\col}}\xspace}
\newcommand{\twocol}{\ensuremath{\textup{2-\col}}\xspace}
\newcommand{\kcol}{\ensuremath{\textup{$\numColors$-\col}}\xspace}
\newcommand{\lkcol}{\ensuremath{\textup{\textsc{List}-$\numColors$-\col}}\xspace}
\newcommand{\klcol}{\ensuremath{\textup{$\numColors$-\textsc{List}-\col}}\xspace}
\newcommand{\dset}{\ensuremath{\textup{\textsc{Dominating-Set}}}\xspace}
\newcommand{\twosat}{\textsc{2-Sat}\xspace}
\newcommand{\p}{\textsf{P}\xspace}
\newcommand{\np}{\textsf{NP}\xspace}
\newcommand{\qp}{\textsf{QP}\xspace}
\newcommand{\bigO}{\ensuremath{\mathcal{O}}\xspace}

\newcommand{\nogoodBase}{\ensuremath{a}\xspace}
\newcommand{\nogoodLength}{\ensuremath{l}\xspace}
\newcommand{\position}{\ensuremath{p}\xspace}
\newcommand{\variablePositions}{\ensuremath{\mathcal{P}}\xspace}
\newcommand{\fixedPositions}{\ensuremath{\mathcal{F}}\xspace}
\newcommand{\chainLength}{\ensuremath{r}\xspace}
\newcommand{\colorone}{\ensuremath{\alpha}\xspace}
\newcommand{\colortwo}{\ensuremath{\beta}\xspace}
\newcommand{\terminalIndex}{\ensuremath{t}\xspace}
\newcommand{\terminal}{\ensuremath{q}\xspace}
\newcommand{\terminals}{\ensuremath{\terminal_1, \dots, \terminal_\terminalIndex}\xspace}
\newcommand{\chainroot}{\ensuremath{z}\xspace}
\newcommand{\chainroots}{\ensuremath{\chainroot_1, \dots, \chainroot_\terminalIndex}\xspace}

\newcommand{\coordinate}{\ensuremath{\vertex}\xspace}
\newcommand{\coordinates}{\ensuremath{\vertices}\xspace}
\newcommand{\numCoordinates}{\ensuremath{\numVertices}\xspace}
\newcommand{\domain}{\ensuremath{D}\xspace}
\newcommand{\exclbox}{\ensuremath{B}\xspace}
\newcommand{\boxSide}[1]{\ensuremath{M_{#1}}\xspace}
\newcommand{\coordinateValue}{\ensuremath{b}\xspace}
\newcommand{\boxFamily}{\ensuremath{\mathcal B}\xspace}
\newcommand{\currentCode}{\ensuremath{Q}\xspace}
\newcommand{\scope}{\ensuremath{S}\xspace}
\newcommand{\scopeSize}{\ensuremath{\ell}\xspace}
\newcommand{\replayBudget}{\ensuremath{K}\xspace}
\newcommand{\domainProduct}[1]{\prod_{\coordinate\in #1}\domain_\coordinate}
\newcommand{\floor}[1]{\left\lfloor #1\right\rfloor}
\newcommand{\firstName}{\ensuremath{\phi}\xspace}
\newcommand{\secondName}{\ensuremath{\psi}\xspace}
\newcommand{\chainNames}{\ensuremath{\Phi}\xspace}
\newcommand{\colterminal}[1]{\ensuremath{\rest{\coloring}{\subvertices}(\terminal_{#1})}\xspace}  %

\newcommand{\certificateTable}{\ensuremath{W}\xspace}
\newcommand{\initialCertificateTable}{\ensuremath{\certificateTable_0}\xspace}
\newcommand{\projection}[2]{\Pi_{#1}#2}
\newcommand{\slice}[3]{#1_{#2}^{#3}}
\newcommand{\potential}[2]{\Phi(#1,#2)}
\newcommand{\activeCoordinates}{\ensuremath{\subvertices}\xspace}
\newcommand{\targetString}{\ensuremath{x}\xspace}
\newcommand{\restrict}{\mathord{\upharpoonright}}
\newcommand{\localDomainSize}[1]{\alphabetSize_{#1}}
\newcommand{\indicator}[1]{\mathbf 1[#1]}

\newcommand{\defeq}{\mathrel{:=}}
\newcommand{\initialPotential}{\ensuremath{\Phi_0}\xspace}
\newcommand{\tableDomainCount}{\ensuremath{M}\xspace}
\newcommand{\exceptionSet}{\ensuremath{A}\xspace}

\newcommand{\indexI}{\ensuremath{i}\xspace}
\newcommand{\indexJ}{\ensuremath{j}\xspace}
\newcommand{\integer}{\ensuremath{x}\xspace}
\newcommand{\ceil}[1]{\left\lceil #1\right\rceil}
\newcommand{\littleO}{\ensuremath{o}\xspace}
\newcommand{\cycleGraph}{\ensuremath{C}\xspace}
\newcommand{\colorValue}{\ensuremath{\gamma}\xspace}
\newcommand{\colorLiteral}[2]{[#1\text{ receives }#2]}
\newcommand{\coordScope}{\ensuremath{T}\xspace}
\newcommand{\secondCoordinate}{\ensuremath{\vertextwo}\xspace}
\newcommand{\prediction}{\ensuremath{\mu}\xspace}
\newcommand{\uncertifiedSliceCount}{\ensuremath{k}\xspace}
\newcommand{\oracleTime}{\ensuremath{T_{\mathrm{ng}}}\xspace}
\newcommand{\dimension}{\ensuremath{d}\xspace}
\newcommand{\partialClass}{\ensuremath{\mathcal{H}}\xspace}
\newcommand{\partialConcept}{\ensuremath{h}\xspace}
\newcommand{\undefinedValue}{\ensuremath{\bot}\xspace}
\newcommand{\net}{\ensuremath{\mathcal{N}}\xspace}
\newcommand{\netWord}{\ensuremath{f}\xspace}
\newcommand{\fold}{\ensuremath{\mathbin{*}}\xspace}
\newcommand{\foldValue}{\ensuremath{F}\xspace}
\newcommand{\colroot}[1]{\ensuremath{\coloring(\chainroot_{#1})}\xspace}
\newcommand{\anchorVertex}{\ensuremath{r}\xspace}
\newcommand{\anchorTriple}{\ensuremath{\mathbf{\anchorVertex}}\xspace}
\newcommand{\anchorTriples}{\ensuremath{\mathcal{T}}\xspace}
\newcommand{\paletteSubset}{\ensuremath{P}\xspace}
\newcommand{\decisionTask}{\ensuremath{\textup{\textsc{Decision}}}\xspace}
\newcommand{\searchTask}{\ensuremath{\textup{\textsc{Search}}}\xspace}
\newcommand{\countingTask}{\ensuremath{\textup{\textsc{Counting}}}\xspace}
\newcommand{\listdecisionTask}{\ensuremath{\textup{\textsc{List-Decision}}}\xspace}
\newcommand{\listsearchTask}{\ensuremath{\textup{\textsc{List-Search}}}\xspace}
\newcommand{\listcountingTask}{\ensuremath{\textup{\textsc{List-Counting}}}\xspace}
\newcommand{\polyTuring}{\ensuremath{\le_T^p}\xspace}
\newcommand{\polyEquivalent}{\ensuremath{\equiv_T^p}\xspace}
\newcommand{\supportGraph}{\ensuremath{H}\xspace}
\newcommand{\constraint}{\ensuremath{R}\xspace}
\newcommand{\independence}{\ensuremath{\alpha}\xspace}
\newcommand{\exceptionalCore}{\ensuremath{Z}\xspace}
\newcommand{\coreSize}{\ensuremath{z}\xspace}
\newcommand{\edgeProbability}{\ensuremath{p}\xspace}
\newcommand{\densityConstant}{\ensuremath{c_{\edgeProbability}}\xspace}
\newcommand{\randomGraph}{\ensuremath{\mathcal{G}}\xspace}
\newcommand{\probability}{\ensuremath{\mathbb{P}}\xspace}
\newcommand{\commonNeighbor}{\ensuremath{u}\xspace}
\newcommand{\numUnfixed}{\ensuremath{\numVertices_2}\xspace}
\newcommand{\unfixedVertices}{\ensuremath{\vertices_2}\xspace}
\newcommand{\largestClass}{\ensuremath{\vertices^*}\xspace}
\newcommand{\leafTime}{\ensuremath{T}\xspace}
\newcommand{\numComponents}{\ensuremath{h}\xspace}

\tikzset{
  foldVertex/.style={circle,draw,minimum size=7mm,inner sep=0pt,
                     fill=white,font=\small},
  foldTerminal/.style={foldVertex,fill=orange!12},
  foldRoot/.style={foldVertex,fill=blue!10},
  foldSplitTerminal/.style={foldTerminal,fill=orange!28,
                            draw=orange!70!black,line width=1.1pt},
  foldEdge/.style={line width=0.75pt},
  foldRowLabel/.style={anchor=east,font=\small}
}

\newcommand{\drawColoredFold}[4]{%
  \node[foldRowLabel] at (-1.45,0) {$#2$};
  \foreach \foldPosition/\terminalColor/\rootColor in {#4} {
    \ifnum\foldPosition=#3\relax
      \tikzset{currentFoldTerminal/.style={foldSplitTerminal}}
    \else
      \tikzset{currentFoldTerminal/.style={foldTerminal}}
    \fi
    \ifnum\foldPosition=1\relax
      \node[currentFoldTerminal] (#1-q1) at (0,0) {$\terminalColor$};
    \else
      \node[currentFoldTerminal] (#1-q\foldPosition)
        at ({1.5*(\foldPosition-1)},-0.45) {$\terminalColor$};
      \node[foldRoot] (#1-z\foldPosition)
        at ({1.5*(\foldPosition-1)},0.45) {$\rootColor$};
      \draw[foldEdge] (#1-z\foldPosition) -- (#1-q\foldPosition);
      \ifnum\foldPosition=2\relax
        \draw[foldEdge] (#1-q1) -- (#1-z2);
      \else
        \pgfmathtruncatemacro{\previousFoldPosition}{\foldPosition-1}
        \draw[foldEdge] (#1-z\previousFoldPosition) -- (#1-z\foldPosition);
      \fi
    \fi
    \ifnum\foldPosition=8\relax
      \node[anchor=west,font=\small] at (11.05,0.45)
        {$\colroot{8}=\rootColor$};
    \fi
  }
}

\title{Quasipolynomial 3-Coloring of Diameter-2 Graphs \\via Domain Reduction from Nogoods}
\author{Philip Whittington\footnote{Email: \href{mailto:philip.whittington@inf.ethz.ch}{\texttt{philip.whittington@inf.ethz.ch}}}, Department of Computer Science, ETH Zürich, Switzerland}
\date{}

\begin{document}

\maketitle
\begin{abstract}
  3-Coloring on graphs of diameter 2 is a well-studied problem in algorithmic graph theory, yet neither a polynomial-time algorithm nor an \textsf{NP}-completeness proof is known.
  We give the first quasipolynomial algorithm for this problem, with running time $2^{\bigO(\log^3(n))}$ on \(n\)-vertex graphs. 
  The same bound holds for List-3-Coloring and for the decision, search, and exact counting variants of both problems. 
  In particular, this implies that 3-Coloring on graphs of diameter 2 is not \textsf{NP}-complete unless \(\mathsf{NP}\subseteq\mathsf{QP}\).
  
  Our proof has two main ingredients. 
  First, we construct small \emph{nogoods}, that is, partial assignments that cannot be extended to a full solution.
  For 3-Coloring on diameter-2 graphs, we show that such a nonextendable partial coloring exists for every vertex subset of a specified size \(\ell=\Theta(\log n)\) and that it can be found in polynomial time.
  Second, we develop a general domain-reduction technique for solution codes based on the covering and replay argument of Gao, Ma, Rong, and Tran (2025). 
  Using an oracle for nogoods, it constructs pairwise disjoint restrictions that cover all solutions and each remove at least one value from every domain.
  We give explicit bounds on the family size and construction time that yield quasipolynomial bounds for the coloring application.
  It requires neither solution enumeration nor tests of whether arbitrary partial assignments extend. 
  We give a further application to binary constraint satisfaction problems over three values.

  \emph{Note:} Generative AI played a large part in finding the proofs and writing the paper.
  The human author takes full responsibility. A longer declaration on AI usage can be found at the end of this paper.  %
\end{abstract}

\newpage

\section{Introduction}

In a graph of diameter 2, every two vertices are adjacent or share a common neighbor.
Despite this strong structural restriction, many classical graph problems are still \np-complete on such graphs.
The reduction to show this is almost always the same: reducing from the same problem on arbitrary graphs, take the input graph, add a new vertex and connect it to all other vertices, which immediately achieves diameter at most 2, and perhaps increase some parameter by one.\footnote{A notable exception is the \dset problem, where this reduction does not work, but which is nonetheless \np-complete on diameter-2 graphs~\citep{BDPR24dominatingSetFixedDiameter}.}

This technique also works for the \kcol problem for $\numColors \geq 4$, but interestingly not for $\numColors=3$, which would reduce from \twocol on arbitrary graphs and thus not imply \np-hardness.
The complexity of \tcol on diameter-2 graphs is a well-known open problem in algorithmic graph theory, explicitly asked by a multitude of works \citep{BFGP09threeComplexityColoringPkFree,
  BGMOPS22acyclicStarInjectiveDiameter,
  BGMPS21hFreeBoundedDiameterPartitioning,
  BKM12surjectiveHomomorphismSurvey,
  BS26diameterTwoColorfulVCWorkshop,
  CGILSS21bipartiteSmallDiameterColoring,
  DPR21faster3ColoringSmallDiameter,
  GKS26faster3ColouringDiameterThree,
  GP13listColoringTwoSubgraphs,
  Kaminski11openProblemsAlgorithmicGraphTheory,
  KS23inducedCyclesDiameterTwo,
  Mckelli25diameterTwo3Colorings,
  MPS19hFreeBoundedDiameterColouring,
  MPS21generalizedClawLargeGirth,
  MPS21smallCyclesBoundedDiameterColouring,
  MS16smallDiameter3Colorability,
  Murakam26C4SubgraphFreeList3Coloring,
  Paulusma15openGraphColoringProblems,
  Piecyk24oddCycleHomomorphismBoundedDiameter,
  Smith22graphPartitioningInputRestrictions}.
\cite{GKS26faster3ColouringDiameterThree} also explicitly ask for the existence of a quasipolynomial algorithm.

In this work, we take a major step towards resolving this problem.
We show that \tcol, along with \ltcol and their respective search and counting variants, can be solved in
quasipolynomial time, that is, in time $2^{\text{polylog}(n)}$.
Thus, if any of these problems were \np-hard, this would imply $\np \subseteq \qp$.

\begin{restatable}{theorem}{thmQuasiP}\label{thm:quasiP}
    On graphs $\graph$ with diameter 2 and $\numVertices$ vertices, \tcol and \ltcol can be decided in time $2^{\bigO(\log^3(\numVertices))}$, and are thus in \qp. Their search and counting variants can also be computed in this time.
\end{restatable}

A \ltcol instance in which every list has at most two colors can be decided in polynomial time by a reduction to \twosat \citep{APT79linearTwoSAT,Edwards86denseColoring}.
Our aim is therefore to construct a family of restricted list assignments, each allowing at most two colors per vertex, such that every proper coloring respecting the original lists satisfies exactly one of these assignments.
If we can construct this family in quasipolynomial time, we obtain a quasipolynomial algorithm for decision and search, and can extend this to work for counting.
To construct this family, we use partial colorings that cannot extend to a proper coloring of the entire graph.
We call such a partial coloring a \emph{nogood}.

Our proof has two main ingredients.
Our first ingredient uses the diameter-2 condition to find a nogood in polynomial time on every vertex subset of a chosen logarithmic size.

Our second ingredient turns these nogoods into the required family of restricted list assignments.
It builds on the structural covering theorem and replay argument
of \cite{GMRT25VCDimensionDynamics}.
Their construction uses global information about the solution
family to choose its restrictions.
The algorithmic issue is to carry out this argument when the family of proper colorings is given only implicitly.
We show how to carry out a variant of their replay using an explicit table of nogoods, without enumerating solutions or deciding whether arbitrary partial assignments extend.
This domain-reduction method applies more generally to codes equipped with a suitable nogood oracle.

\subsection{Related Work}

\tcol is one of the most common \np-complete problems \citep{GJS76simplifiedNPCompleteGraphProblems}.
Its complexity has been studied on many restricted graph classes, including classes defined by forbidden induced subgraphs \citep{KKTW01forbiddenInducedSubgraphColoring,KMMNPS20PrPsFreeColouring}.

To the best of our knowledge, the first explicit mention of \tcol on diameter-2 graphs was by \cite{BFGP09threeComplexityColoringPkFree}.
The first subexponential algorithm was given by \cite{MS16smallDiameter3Colorability}, with a running time of 
$2^{\bigO\left((\numVertices\log(\numVertices))^{1/2}\right)}$.  %
\cite{DPR21faster3ColoringSmallDiameter} improve this upper bound to $2^{\bigO\left(\numVertices^{1/3}\log(\numVertices)^{2}\right)}$, and include \ltcol.
\cite{MS16smallDiameter3Colorability} also give a polynomial-time algorithm for \tcol on graphs of diameter 2 that have an articulation neighborhood (a set of a vertex and all its neighbors, whose deletion disconnects the graph) after their polynomial-time preprocessing to an irreducible graph.

\paragraph{A note on concurrent results.}
This paper was first publicly available as a submission to STOC from November 5 to December 14, 2026.
On December 18, 2026, \citet{ABKS26concurrent} released a preprint giving the same asymptotic running time for deciding \tcol on graphs of diameter 2.
Two of their authors had already announced ongoing work on the connection between this problem and VC dimension in February 2026 \citep{BS26diameterTwoColorfulVCWorkshop}, as we acknowledged in our initial release.

Both papers follow a similar approach.
First, both exploit the fact that two differently colored vertices force the color of any common neighbor to construct a nogood on every sufficiently large vertex subset.
We construct chains of such forced vertices and derive a contradiction when two chains force incompatible colors at the same vertex.
\citet{ABKS26concurrent} instead maintain a growing set of vertices on which they can force any two distinct colors at any prescribed pair of vertices.
Both arguments yield a logarithmic upper bound on the size of a shattered set.

Second, both papers use these nogoods to construct a quasipolynomial number of two-list instances that together cover all proper colorings and can individually be solved using \twosat.
Here the techniques differ more substantially.
\citet{ABKS26concurrent} use PAC list learning and boosting to obtain a sample compression scheme and enumerate all compressed representations.
Our approach builds on the covering argument of \citet{GMRT25VCDimensionDynamics}.
We maintain a table of nogoods and use the number of uncertified subsets as a potential to bound the number of exceptional choices needed to reconstruct a restricted instance.
Our construction additionally guarantees that the resulting instances have pairwise disjoint solution sets, which allows us to extend the algorithm to exact counting.

\paragraph{Combination with forbidden graph structures.}
Several works study the combined effect of a diameter bound and forbidden induced subgraphs.
\cite{MPS19hFreeBoundedDiameterColouring,MPS21generalizedClawLargeGirth} consider coloring such classes, including restrictions on short cycles.
\cite{MPS21smallCyclesBoundedDiameterColouring} give polynomial-time algorithms for \ltcol on graphs of diameter 2 that are $\cycleGraph_5$-free or $\cycleGraph_6$-free, and for several classes obtained by forbidding two induced cycles.
\cite{KS23inducedCyclesDiameterTwo} extend these results to graphs that contain neither an induced $\cycleGraph_4$ nor an induced $\cycleGraph_\indexI$, for every fixed $\indexI>4$, and to graphs containing neither an induced $\cycleGraph_3$ nor an induced $\cycleGraph_7$.
\cite{BGMPS21hFreeBoundedDiameterPartitioning} give a linear-time
algorithm for \tcol on chair-free graphs of any fixed diameter.
Recently, \cite{Murakam26C4SubgraphFreeList3Coloring} gave a polynomial-time algorithm for \ltcol on graphs of diameter 2 with no $\cycleGraph_4$ as a subgraph.
Here, the forbidden cycle need not be induced, so this is a different restriction from forbidding induced $\cycleGraph_4$.

\paragraph{Diameter 3.}

In addition to the results mentioned above, \cite{MS16smallDiameter3Colorability} show that \tcol is \np-hard for graphs of diameter 3, even if the graph is triangle-free and of minimum degree $\mindeg=\Theta(\numVertices^\eps)$ for any fixed $\eps\in[0,1)$.
They also show that, assuming ETH, no algorithm can solve \tcol on graphs of diameter 3 in time $2^{\littleO(\sqrt{\numVertices})}$.
They further give a \tcol algorithm with time complexity $2^{\bigO\left(\min\{\mindeg\maxdeg, \numVertices\log(\mindeg)/\mindeg\}\right)}$ on irreducible graphs of diameter 3, where $\mindeg\geq2$ and $\maxdeg$ are the minimum and maximum degrees after their polynomial-time preprocessing.
In another work already mentioned above, \cite{DPR21faster3ColoringSmallDiameter} also give a $2^{\bigO\left((\numVertices\log(\numVertices))^{2/3}\right)}$ algorithm for \ltcol of graphs with diameter 3. %
This was further improved by \cite{GKS26faster3ColouringDiameterThree} to $2^{\bigO\left((\numVertices)^{2/3 - \eps}\right)}$ for any fixed $\eps < 1/33$.

\paragraph{Other problems on graphs of bounded diameter.}
\cite{BGMOPS22acyclicStarInjectiveDiameter} study acyclic, star, and injective coloring, while \cite{Piecyk24oddCycleHomomorphismBoundedDiameter} studies homomorphisms to odd cycles, which generalize \tcol.
\cite{CGILSS21bipartiteSmallDiameterColoring} consider list coloring and precoloring extension on bipartite graphs of small diameter.
Their results also show why the distinction between a fixed palette and a bound on individual list sizes matters.
Outside coloring, \cite{BDPR24dominatingSetFixedDiameter} prove that \dset on claw-free graphs is polynomial-time solvable for diameter at most 2 and \np-complete for every fixed diameter at least 3.
\cite{DEKOP26constantDiameterGraphWidth} study when forbidden subgraphs, together with a constant diameter bound, imply bounds on graph width parameters.

\paragraph{Shattering.}

The connection to shattering comes from viewing the proper colorings as a family of strings.
A subset of coordinates is \emph{shattered} if every assignment on that set occurs as the restriction of a string in the family.
Thus, finding a nogood on a set proves that this set is not shattered.
The binary notion is the basis of VC dimension; multivalued versions were studied by \cite{KM78coordinateDensity,Steele78allPossibleColumns,FS12optimalMultivaluedShattering}.

For our purposes, the relevant results concern covers by total
words such that every partial word in the given family differs
from some covering word at each of its defined coordinates.
\cite{HY09combinatorialLemmasDynamics} proved a multivalued
covering bound in their work on dynamical systems.
\cite{AHHM21PACLearnabilityPartialConceptClasses} proved that
a partial binary concept class on finitely many coordinates
and of bounded VC dimension admits a disambiguation of
quasipolynomial size: a family of total binary words containing
an extension of each partial word.
Complementing these total words gives the binary version of
the avoiding covers above.
\cite{GMRT25VCDimensionDynamics} extended this argument to more
than two values and improved the earlier multivalued covering
bound.
We recall their covering result and its relation to our
construction in \Cref{subsec:vcdim}.

\subsection{Organisation of the Paper}

\Cref{sec:preliminaries} introduces the notation and recalls the covering argument behind VC replay.
\Cref{sec:algorithm} formally introduces our two main ingredients, sketches their proofs and combines them into the new coloring algorithm.
The full proofs are given in the next two sections: \Cref{sec:domainReduction} proves the general domain-reduction theorem, and \Cref{sec:nogoods} constructs nonextendable partial colorings using the diameter restriction.
Further, \Cref{sec:counttwocol} gives a helper algorithm for counting on two-list instances,
\Cref{sec:equivalences} relates ordinary and list coloring for decision, search, and exact counting, and
\Cref{sec:otherapplications} gives an application of the domain-reduction technique to binary constraint satisfaction problems.
We conclude with \Cref{sec:conclusion}, which discusses our results and future questions, and a declaration on AI use.

\section{Preliminaries}\label{sec:preliminaries}

$[\integer]$ denotes the first $\integer$ positive integers, that is, $[\integer] = \{\indexI \in \N \mid 1 \leq \indexI \leq \integer\} = \{1,2,\dots, \integer\}$.

\subsection{Graphs and Colorings}

A \emph{graph} $\graph = (\vertices, \edges)$ consists of $\numVertices$ \emph{vertices} $\vertices = \{\vertex_\indexI \mid \indexI \in [\numVertices]\}$ and $\numEdges$ undirected \emph{edges} $\edges \subseteq \binom{\vertices}{2}$ without self-loops, i.e., $\{\vertex, \vertex\} \notin \edges$ for all $\vertex \in \vertices$. 
The vertices follow a fixed ordering $\vertex_1, \dots, \vertex_\numVertices$.
The \emph{distance} $\distance(\vertex, \vertextwo)$ of two vertices is the length of a shortest path between them (or $\infty$ if none exists).
The \emph{diameter} of a graph is the largest distance between any two vertices.
Therefore, in a graph of diameter 2, every two (different) vertices are adjacent or have a common neighbor.

A \emph{$\numColors$-coloring} of a graph is an assignment $\coloring\colon \vertices \to \colors$ from the vertices to a set of $\numColors$ \emph{colors} $\colors$. 
We number the colors $\colors = \{0,\dots,\numColors-1\}$, which will become convenient later.
A coloring is called \emph{proper} if for any edge $\edge = \{\vertex, \vertextwo\}$, the two incident vertices have different colors, i.e., $\coloring(\vertex) \neq \coloring(\vertextwo)$.
A \emph{list-$\numColors$-coloring} is a coloring that additionally abides by the restrictions set by a \emph{list assignment} $\clists\colon \vertices \to 2^\colors$, in the sense that for all vertices $\vertex$, $\coloring(\vertex) \in \clists(\vertex)$.
For $\subvertices \subseteq \vertices$, we let $\rest\graph\subvertices$, $\rest\coloring\subvertices$, and $\rest\clists\subvertices$ %
denote the (induced) restriction of a graph, coloring, or list assignment to $\subvertices$. %

\begin{definition}[The $\kcol$ problem]
  Given a graph $\graph$ and a number of colors $\numColors$, does $\graph$ admit a proper $\numColors$-coloring?
\end{definition}

\begin{definition}[The $\lkcol$ problem]
  Given a graph $\graph$, a number of colors $\numColors$ and a list assignment $\clists$, does $\graph$ admit a proper list-$\numColors$-coloring respecting $\clists$?
\end{definition}

Note that here, every list $\clist(\vertex)$ is a subset of the same set $\colors$ of $\numColors$ colors.
This is not to be confused with the similarly named $\klcol$ problem, where every list has at most $\numColors$ colors, but the total number of possible colors is unbounded, which is a significantly different problem and known to be \np-complete even on bipartite graphs of diameter 2 \citep{CGILSS21bipartiteSmallDiameterColoring}.

For either coloring problem, the \emph{search} variant asks for a proper coloring, or a report that no such coloring exists.
The \emph{counting} variant asks for the number of proper colorings.
We keep the color names fixed when counting, so colorings that differ by a permutation of the colors count separately.
\Cref{sec:equivalences} discusses polynomial-time dependencies between these tasks and their ordinary and list versions.

\subsection{Codes, Nogoods, and Boxes}

A \emph{code} $\code$ is a set of strings over a universe $\coordinates$, where each coordinate $\coordinate \in \coordinates$ has a finite domain $\domain_\coordinate$.
We denote $\localDomainSize{\coordinate} = |\domain_\coordinate|$ and  $\alphabetSize=\max_{\coordinate\in\coordinates}|\domain_\coordinate|$.
A \emph{word} on $\subvertices\subseteq\coordinates$ is an element of $\domainProduct{\subvertices}$, which we also regard as a function on $\subvertices$.
For $\word\in\domainProduct{\coordinates}$, its \emph{restriction} $\word\restrict_\subvertices$ keeps precisely these coordinates.
In particular, a code satisfies $\code\subseteq\domainProduct{\coordinates}$.
There is exactly one word on the empty set, namely the empty function.
A nogood $\nogood{\subvertices}$ for a code $\code$ is a word on $\subvertices$ that cannot be extended to any word in $\code$ \citep[Definition~4.4]{VanBeek06backtrackingSearch}.

The set of proper (list-)$\numColors$-colorings on a graph $\graph$ can be interpreted as a code $\colcode = \{\word \in \colors^{\vertices} \mid \word_\vertex \in \clists(\vertex) \,\forall \vertex \in \vertices, \word_\vertex \neq \word_\vertextwo \,\forall \{\vertex, \vertextwo\} \in \edges\}$, where the $\indexI$-th entry of a word $\word$ corresponds to the color assigned to vertex $\vertex_\indexI$.
The coordinates thus correspond to vertices, and their domains to allowed colors.

We now define \emph{boxes}, which allow us to restrict the domains of coordinates.

\begin{definition}[Box]\label{def:box}
  A \emph{box} in $\domainProduct{\coordinates}$ is a set
  \[
    \exclbox=\prod_{\coordinate\in\coordinates} \boxSide{\coordinate},
    \qquad \boxSide{\coordinate}\subseteq\domain_\coordinate.
  \]
  We call $\boxSide{\coordinate}$ its side at $\coordinate$.
\end{definition}

Intersecting a code with a box leaves only the strings where every coordinate fits the box's domain.
We say that a family of boxes $\boxFamily$ \emph{covers} a code $\currentCode$ if
\[
  \currentCode\subseteq\bigcup_{\exclbox\in\boxFamily}\exclbox.
\]
The boxes may also contain words outside the code.
If they are pairwise disjoint, their intersections with the code partition its words:
\[
  \currentCode=\dot\bigcup_{\exclbox\in\boxFamily}(\currentCode\cap\exclbox).
\]
This distinction will matter when we use the boxes to restrict a coloring instance: all graph edges and original lists still have to be respected.

We say that $\subvertices\subseteq\coordinates$ is \emph{shattered} by $\code$ if
\[
  \{\word\restrict_\subvertices\mid\word\in\code\}
  =\domainProduct{\subvertices}.
\]
Equivalently, there is no nogood on $\subvertices$.
If every set of size $\scopeSize$ has a nogood, no set of size at least $\scopeSize$ can be shattered: the restriction of a shattered set to any smaller set would also be shattered.

\subsection{Complexity Classes}

We write \p for the class of decision problems solvable in deterministic polynomial time, and \np for those whose yes-instances admit polynomial-size certificates verifiable in polynomial time.
The class \qp consists of decision problems solvable in deterministic time
\[
  2^{\bigO((\log N)^c)}
\]
for some constant $c\geq1$, where $N$ is the input length.
Such a running time is called \emph{quasipolynomial}.
For the graph instances considered here, the input length is polynomially related to the number of vertices, so our bound $2^{\bigO(\log^3\!\numVertices)}$ is quasipolynomial.

Quasipolynomial running times are preserved under polynomial-time reductions: replacing $N$ by $N^{\bigO(1)}$ preserves a bound of the above form.
Consequently, if an \np-hard decision problem belongs to \qp, then $\np\subseteq\qp$.

\subsection{Nets from Bounded VC Dimension}\label{subsec:vcdim}

We briefly recall the covering result that motivates our construction \citep[Theorem~1.2]{GMRT25VCDimensionDynamics}.
Let $\partialClass\subseteq(\alphabet\cup\{\undefinedValue\})^{\coordinates}$ be a family of partial words, where $\undefinedValue$ means that the coordinate is undefined and $|\alphabet|=\alphabetSize\geq2$.
A set is shattered if every word in $\alphabet^\subvertices$ appears as a restriction of a member of $\partialClass$ that is defined throughout $\subvertices$.
A \emph{net} for $\partialClass$ is a family $\net\subseteq\alphabet^{\coordinates}$ such that for every $\partialConcept\in\partialClass$ there is a word $\netWord\in\net$ with
$\partialConcept(\coordinate)\ne\netWord(\coordinate)$ whenever $\partialConcept(\coordinate)\ne\undefinedValue$.

  For $1\leq\dimension\leq\numCoordinates$, if no set of size larger than $\dimension$ is shattered, \citet*[Theorem~1.2]{GMRT25VCDimensionDynamics} show that such a net exists with
\[
  |\net|\leq\sum_{\indexJ=0}^{\min\{\replayBudget,\numCoordinates\}}
    \binom{\numCoordinates}{\indexJ},
  \qquad
  \replayBudget=\floor{\log_{\alphabetSize/(\alphabetSize-1)}
    \sum_{\indexJ=0}^{\dimension}\binom{\numCoordinates}{\indexJ}}.
\]
For total words, each $\netWord$ describes a box whose side at $\coordinate$ is $\alphabet\setminus\{\netWord(\coordinate)\}$.
The net therefore gives a cover by boxes with smaller domains.

Their proof uses the number of shattered sets as a potential, which they call the \emph{shattering strength} \citep[Section~3]{GMRT25VCDimensionDynamics}.
At each coordinate, they consider the slices obtained by fixing one value and select a value whose slice minimizes this potential.
Passing to this slice reduces the potential by a factor of at most $(\alphabetSize-1)/\alphabetSize$.
For a fixed target word, they pass to the slice whenever the selected value equals the target value.
The target remains in the family, so the potential stays at least one and bounds the number of such agreements.
The other selected values can already be excluded.
One can reconstruct the choices by recording the positions of agreement and replaying the scan.
Enumerating the possible sets of these exceptional positions gives the stated bound.

Our construction follows this \emph{potential and replay} argument.
The difficulty is that the shattering strength of an implicitly given coloring code need not be easy to compute.
In \Cref{sec:domainReduction}, we instead maintain a table of known nogoods and count the scopes of size less than $\scopeSize$ on which it has no entry.
Every shattered scope contributes to this count, and so may unshattered scopes whose nogoods are not stored.
Thus, our potential can overestimate the shattering strength.
We show that updates computed from the table alone still satisfy the contraction bound.
This makes the argument effective using nogood certificates, without enumerating the solution family.

\section{Algorithm and Proof Overview}\label{sec:algorithm}

We first state the two main ingredients to our proof as separate theorems and sketch their proofs. Then we show how to apply them to yield our main result.

\begin{restatable}{theorem}{thmnogoodFinder}\label{thm:nogoodfinder}
  Let $\graph$ be a graph of diameter at most 2 with $\numVertices\geq8$ vertices.
  For every subset $\subvertices \subseteq \vertices$ of size $\nogoodLength=5\ceil{\log_4(\numVertices+1)}-2$, there is a partial 3-coloring $\rest\coloring\subvertices\colon\subvertices\to\colors$ that cannot be extended to a proper 3-coloring $\coloring$ of $\vertices$ on $\graph$.
  Such a partial coloring can be computed in polynomial time.
\end{restatable}

\begin{proof}[Proof Sketch]
  If $\subvertices$ contains at least one edge, $\rest\coloring\subvertices\colon\vertex \mapsto 1$ cannot be extended to a proper coloring, as the coloring condition on this edge will be violated.
  This is the easy case, where we can already force the contradiction just from the vertices and edges within $\subvertices$.

  Otherwise, $\subvertices$ is an independent set. 
  We call the vertices of $\subvertices$ \emph{terminals}, and we know that each pair of terminals has a common neighbor (which is not a terminal).
  In this case, we want to show that we can find a coloring of the terminals which iteratively forbids colors at the neighbors, until there eventually is a vertex with no available color.

  Starting with the first terminal as its root, we build a \emph{chain} by combining the current root with the next terminal.
  If the current root is adjacent to the next terminal, suitable colors on the prefix and the next terminal already give a nogood.
  They cannot be equal, as $\subvertices$ is an independent set.
  If they are nonadjacent, a common neighbor becomes the new root.
  Whenever the current root and the next terminal have different colors, this new root must take the third color.
  Suitable terminal colors therefore force colors along the chain.

  To obtain many chains from few terminals, let $\nogoodBase=\ceil{\log_4(\numVertices+1)}$ and use sequences of length $2\nogoodBase-2$.
  At the \emph{variable positions}, namely position 1 and every even position, we choose a terminal from a separate pool of four vertices; at each remaining position, we use one fixed terminal.
  These mutually disjoint pools and fixed terminals use $4\nogoodBase+(\nogoodBase-2)=5\nogoodBase-2$ vertices but give $4^{\nogoodBase}>\numVertices$ terminal sequences.
  Unless a chain ends prematurely and thus yields a nogood during construction, two chains must therefore end at the same root.

  We now seek one coloring of their terminals that forces different colors at this common root.
  We call the colors $1$ and $2$ \emph{nonzero}.
  For an even-length chain, give the first two terminals different nonzero colors, and give each subsequent pair of terminals the same nonzero color.
  After the first two terminals, the root has color 0, and each further pair returns it to color 0.
  A second pattern puts color 0 at one variable position and adjusts the nonzero colors to force a nonzero final color instead.

  Choose a position where the two chains select different terminals, and give the terminal used only by the first chain color 0.
  We apply the second pattern to this chain and the first pattern to the other.
  The key point is that their requirements can be satisfied even on shared terminals.
  Both patterns impose only equalities and inequalities among the remaining terminal colors, which lie in $\{1,2\}$.
  Draw an auxiliary graph on these terminals, with an edge for each required equality or inequality.
  For these particular patterns, the requirements form paths when the chains differ only at the chosen position.
  Further differences split shared terminals, and the resulting auxiliary graph remains a forest.
  We can therefore choose a color in each component and propagate it, keeping the color across an equality and switching it across an inequality.
  Thus, one terminal coloring forces the common root to have both color 0 and a nonzero color, a contradiction.

  Assigning arbitrary colors to unused terminals gives the required nogood on $\subvertices$.
  Since $4^{\nogoodBase}=\bigO(\numVertices)$ and each chain has $\bigO(\log\numVertices)$ positions, the construction takes polynomial time.

  The full proof in \Cref{sec:nogoods} includes illustrations of the chains, the color patterns, and their compatibility in Figures~\ref{fig:connector-chain},
\ref{fig:fold-pattern-examples}, and~\ref{fig:overlap-components}.

\end{proof}

\begin{restatable}{theorem}{thmDomainReduction}\label{thm:domainReduction}
  Let $\coordinates$ be a set of coordinates,  $|\coordinates|=\numCoordinates$, let every coordinate domain be finite and satisfy $|\domain_\coordinate| \geq 2$, and set $\alphabetSize=\max_{\coordinate\in\coordinates}|\domain_\coordinate|$.
  Let $\currentCode\subseteq\domainProduct{\coordinates}$ be any code (possibly given implicitly), and $1 \leq \scopeSize \leq \numVertices$.
  Suppose that, for every $\scopeSize$-subset $\scope$ of $\coordinates$, a polynomial-time oracle returns a nogood $\nogood{\scope}\in\domainProduct{\scope}$ for $\currentCode$.
  Then one can construct a family $\boxFamily$ of pairwise disjoint boxes with 
  \[
   \currentCode = \dot\bigcup_{\exclbox\in\boxFamily}(\currentCode\cap \exclbox).
  \]
  This family satisfies
  \[
  |\boxFamily| \le \sum_{\indexJ=0}^{\min\{\replayBudget, \numVertices\}} \binom{\numVertices}{\indexJ},
  \qquad
  \replayBudget=\floor{\log_{\alphabetSize/(\alphabetSize-1)} \sum_{\indexJ=0}^{\scopeSize-1}\binom{\numVertices}{\indexJ}}.
  \]

  Each box reduces every domain by at least one element, that is, $\boxSide{\coordinate}\subsetneq\domain_\coordinate$ for every box $\exclbox$ and every coordinate $\coordinate$.
  For any $\alphabetSize$, both the family size and the construction time are
  \[
      \exp\left(\bigO(\alphabetSize\scopeSize \log^2(\numVertices+1))\right) \, ,
  \]
  up to polynomial factors in the input size.
\end{restatable}

\begin{proof}[Proof Sketch]

  Our goal is to reduce every domain while covering all valid solutions.
  Let us first make a naive attempt to construct a single box that preserves
  a fixed solution $\targetString\in\currentCode$.

  We initialize a table with one nogood on every $\scopeSize$-subset
  and then scan the coordinates in a fixed order.
  At each coordinate, we intuitively try to remove a value that occurs in many
  nogoods, which give examples of forbidden combinations involving
  that value.
  More precisely, we choose a value $\coordinateValue$ so that fixing
  it would fill as many previously empty table entries as possible.
  We tentatively predict that the target does not use this value,
  and therefore that we can remove it.

  If this prediction is correct, we exclude $\coordinateValue$ from the
  box's domain and \emph{project} the table: we discard entries
  involving the processed coordinate and retain the others.
  If the prediction is wrong, the target solution uses $\coordinateValue$.
  We retain only $\coordinateValue$ in the box's domain and \emph{slice} the table,
  using matching nogoods to obtain smaller nogoods on the remaining
  coordinates.
  Either way, we reduce the domain while preserving the target.

  A computable potential counts subsets of fewer than $\scopeSize$
  remaining coordinates on which no nogood is stored.
  The chosen value minimizes this potential after slicing.
  The key estimate shows that slicing at the chosen value
  decreases the potential by at least $1/\alphabetSize$ of its
  current value, while projection cannot increase it.
  The initial potential is at most
  $(\numCoordinates+1)^{\scopeSize}$.
  Along choices preserving the target, the potential remains positive.
  It follows that at most $\replayBudget$ predictions are wrong, where
  \[
    \replayBudget
      =\bigO(\alphabetSize\scopeSize\log(\numCoordinates+1)).
  \]

  We now explain the boxes and bound their number.
  We cannot observe which predictions are wrong, so we enumerate all sets of at most $\replayBudget$ such positions, called \emph{exceptional positions}.
  For each set, we replay the process, retaining only the chosen value at exceptional positions and excluding it elsewhere.
  Every valid solution determines one of these sets, so the resulting boxes cover all solutions.
  There are at most $(\numCoordinates+1)^\replayBudget$ candidate
  sets: each set can be encoded by listing its positions in
  increasing order and padding with zeros to length $\replayBudget$.
  Consequently,
  \[
    |\boxFamily| = \exp\left(\bigO(\alphabetSize\scopeSize \log^2(\numVertices+1))\right).
  \]

  Each replay starts from the same table and makes all choices
  deterministically.
  At the first position where two sets of exceptional positions differ,
  the replays still have the same table and choose the same value.
  One retains only this value, while the other excludes it,
  so their boxes are disjoint.
\end{proof}

\subsection{Combining the Two Main Ingredients}

We only prove the main theorem for the counting variant of \ltcol.
All other statements follow immediately from the dependencies described in \Cref{sec:equivalences}.

\thmQuasiP*

\begin{proof}
  If $\numVertices<8$, we can enumerate all colorings in constant time.
  Otherwise, set
  \[
    \nogoodBase=\ceil{\log_4(\numVertices+1)},
    \qquad \nogoodLength=5\nogoodBase-2.
  \]
  These parameters satisfy $\nogoodLength\in\bigO(\log\numVertices)$ and $\nogoodLength\leq\numVertices$.
  For $8\leq\numVertices\leq15$, the latter follows from $\nogoodLength=8$.
  For $\nogoodBase\geq3$, we have $5\nogoodBase-2\leq4^{\nogoodBase-1}\leq\numVertices$, where the first inequality follows by induction on $\nogoodBase$.

  For every $\nogoodLength$-subset $\subvertices$ of $\vertices$, \Cref{thm:nogoodfinder} gives a partial 3-coloring that cannot be extended to a proper 3-coloring.
  In particular, it cannot extend to a proper coloring respecting $\clists$.
  We therefore apply \Cref{thm:domainReduction} to $\colcode$, with $\coordinates=\vertices$, $\domain_\coordinate=\colors=\{0,1,2\}$ at every coordinate, and $\scopeSize=\nogoodLength$.
  We use the full 3-color domains here, even if an original list is smaller, so every constructed nogood belongs to the required product of domains.  %

  The theorem gives a family $\boxFamily$ of pairwise disjoint boxes covering $\colcode$, each with at most two colors at every vertex.
  For each box $\exclbox\in\boxFamily$, define a list assignment
  \begin{equation}
    \clists_\exclbox(\vertex)=\clists(\vertex)\cap\boxSide{\vertex}.
    \label{eq:leaf-lists}
  \end{equation}
  We retain the entire graph $\graph$ and solve the resulting list instance.

  To count the number of solutions, we use \Cref{lem:two-list-counting} on each restricted list instance.
  Since the boxes are pairwise disjoint, every proper coloring occurs in exactly one of them, and therefore
  \begin{equation}
    |\colcode|=\sum_{\exclbox\in\boxFamily}|\code(\graph,\clists_\exclbox)|.
    \label{eq:counting-boxes}
  \end{equation}
  
  The graph is still the original graph of diameter at most 2, so the counting lemma applies in every box.

  Finally, the nogood computation takes polynomial time on each subset. 
  Since $\scopeSize\in\bigO(\log(\numVertices))$, \Cref{thm:domainReduction} constructs 
  \[
    \exp\!\left(\bigO(\scopeSize\log^2\numVertices)\right)
    =2^{\bigO(\log^3\numVertices)}
  \]
  boxes in the same time bound.
  For decision and search, the work per box takes polynomial time.
  For counting, it is in $\exp(\bigO(\log^2\numVertices))$ by \Cref{lem:two-list-counting}, which also does not change the overall bound.
  Adding the counts takes polynomial time per box, since the total is at most $3^{\numVertices}$ and has $\bigO(\numVertices)$ bits.  %
\end{proof}

\section{Reducing Coordinate Domains via Nogood Replay}\label{sec:domainReduction}

We use nogoods to partition an implicitly given code into subcodes with smaller domains at every coordinate.
We describe this technique %
in a general fashion, and only formalize  %
the connection to \tcol when combining the results.
Singleton coordinates can first be fixed to their unique values and removed, preserving solutions bijectively.
We therefore restrict attention to nontrivial domains, that is, domains of size at least two.
Suppose that each coordinate $\coordinate$ has a finite domain $\domain_\coordinate$, set $\alphabetSize=\max_\coordinate|\domain_\coordinate|$, and let the implicit code $\currentCode\subseteq\domainProduct{\coordinates}$ come with an efficient procedure or oracle that returns one nogood on every $\scopeSize$-set.  
We show that we can then transform the problem into $\exp\!\left(\bigO(\alphabetSize\scopeSize\log^2\numVertices)\right)$ many subcodes of the initial code, where each subcode is a subset of the code with each domain reduced by at least one element.
Any solution to the initial code will appear exactly once in these subcodes, and the subcodes contain no additional solutions.
This transformation is formalized  %
by boxes, which partition the code. 
The information extracted from the nogoods guarantees that the code is still covered.
For convenience, we repeat the theorem here.
The rest of the section is devoted to the full proof.

\thmDomainReduction*

\subsection{Certificate Tables under Projection and Slicing}

We now define a \emph{certificate table} $\certificateTable$ to store nogoods for scopes of size at most $\scopeSize$, and describe how to update this table.
A \emph{scope} is a subset of the current active coordinates $\activeCoordinates\subseteq\coordinates$.
The table is a partial map: for each scope $\coordScope$ of size at most $\scopeSize$, it stores at most one word on $\coordScope$, or has no entry.
We call a scope \emph{certified} if its entry is defined, and \emph{uncertified} otherwise.
The table is \emph{sound} for $\currentCode\subseteq\domainProduct{\activeCoordinates}$ if every stored word is a nogood for that code.

We use the potential
\begin{equation}
  \potential{\activeCoordinates}{\certificateTable}
    =\bigl|\{\coordScope\subseteq\activeCoordinates\mid
      |\coordScope|<\scopeSize,\ \certificateTable(\coordScope)
      \text{ is undefined}\}\bigr|.
  \label{eq:potential}
\end{equation}

An uncertified scope may still have a nogood that is unknown to the table.
Thus, this potential can count more sets than the shattering potential discussed earlier, but it can be computed directly from the stored entries.
\certificateTable is initialized with one given nogood on each scope of size $\scopeSize$, and is thus sound for $\currentCode$.
There are two update mechanisms for the certificate table: \emph{projecting} and \emph{slicing}.
For $\coordinate\in\activeCoordinates$, define the projected code
\[
 \projection{\coordinate}{\currentCode}
 =\{\targetString\restrict_{\activeCoordinates\setminus\{\coordinate\}}:
       \targetString\in\currentCode\}
\]
and the exact-$\coordinateValue$ slice
\[
 \slice{\currentCode}{\coordinate}{\coordinateValue}
 =\{\targetString\restrict_{\activeCoordinates\setminus\{\coordinate\}}:
       \targetString\in\currentCode,\ \targetString(\coordinate)=\coordinateValue\}.
\]

The projection table $\projection{\coordinate}{\certificateTable}$
is defined on $\activeCoordinates\setminus\{\coordinate\}$ and retains
every entry whose scope avoids $\coordinate$.
Scopes containing $\coordinate$ are removed from consideration
and no longer contribute to the potential.

For $\coordinateValue\in\domain_\coordinate$, the exact-slice table $\slice{\certificateTable}{\coordinate}{\coordinateValue}$ is defined on $\activeCoordinates\setminus\{\coordinate\}$ by these priority rules for every $\coordScope$ of size at most $\scopeSize$:
\begin{enumerate}[label=(\roman*)]
  \item if $\certificateTable(\coordScope)$ is defined, retain it;
  \item otherwise, if $\certificateTable(\coordScope\cup\{\coordinate\})$ is defined and its value at $\coordinate$ is $\coordinateValue$, store $\certificateTable(\coordScope\cup\{\coordinate\})\restrict_\coordScope$ in $\slice{\certificateTable}{\coordinate}{\coordinateValue}(\coordScope)$;
  \item otherwise, leave the entry undefined.
\end{enumerate}

We retain entries whose scopes do not contain $\coordinate$.
Entries assigning $\coordinateValue$ at $\coordinate$ can supply smaller nogoods wherever the corresponding table entry is still undefined.
By this procedure, the nogoods stay valid under the assumption that the value at $\coordinate$ is $\coordinateValue$, which will be enforced by the boxes. %

\begin{lemma}[Sound updates]
\label{lem:update-soundness}
If $\certificateTable$ is sound for $\currentCode$, then $\projection{\coordinate}{\certificateTable}$ is sound for $\projection{\coordinate}{\currentCode}$ and $\slice{\certificateTable}{\coordinate}{\coordinateValue}$ is sound for $\slice{\currentCode}{\coordinate}{\coordinateValue}$.
If $\certificateTable$ has an entry on every $\scopeSize$-subset of $\activeCoordinates$, then every updated table has an entry on every $\scopeSize$-subset of $\activeCoordinates\setminus\{\coordinate\}$.
\end{lemma}

\begin{proof}
A retained nogood on $\coordScope$ does not involve $\coordinate$.
If it occurred in a projected word or an exact-slice word, it would occur in the corresponding original word of $\currentCode$, contradicting soundness.

Now suppose that the slice table derives its word on $\coordScope$ from a word on $\coordScope\cup\{\coordinate\}$.
If the restricted word occurred in $\slice{\currentCode}{\coordinate}{\coordinateValue}$, its witness would have value $\coordinateValue$ at $\coordinate$ and would therefore realize the entire stored word on $\coordScope\cup\{\coordinate\}$.
This again contradicts soundness.
Finally, an $\scopeSize$-set that remains after deleting $\coordinate$ already had a table entry, which the first priority rule retains.
\end{proof}

Projection cannot increase the potential:
\begin{equation}
 \potential{\activeCoordinates\setminus\{\coordinate\}}
           {\projection{\coordinate}{\certificateTable}}
 \le \potential{\activeCoordinates}{\certificateTable},
 \label{eq:projection-potential}
\end{equation}
because the left side counts only old uncertified scopes that avoid $\coordinate$.

\begin{lemma}[Coordinatewise slice inequality]
\label{lem:q-slice}
Let $\localDomainSize{\coordinate}=|\domain_\coordinate|$.
Suppose \certificateTable has an entry on every \scopeSize-subset of \activeCoordinates.
For every $\coordinate\in\activeCoordinates$,
\begin{equation}
 \sum_{\coordinateValue\in\domain_\coordinate}
    \potential{\activeCoordinates\setminus\{\coordinate\}}
              {\slice{\certificateTable}{\coordinate}{\coordinateValue}}
 \le (\localDomainSize{\coordinate}-1)
       \potential{\activeCoordinates}{\certificateTable}.
 \label{eq:q-slice}
\end{equation}
Consequently, a minimum-potential label $\prediction$ satisfies
\begin{equation}
 \potential{\activeCoordinates\setminus\{\coordinate\}}
           {\slice{\certificateTable}{\coordinate}{\prediction}}
 \le \frac{\localDomainSize{\coordinate}-1}{\localDomainSize{\coordinate}}
       \potential{\activeCoordinates}{\certificateTable}
 \le \frac{\alphabetSize-1}{\alphabetSize}
       \potential{\activeCoordinates}{\certificateTable}.
 \label{eq:q-contraction}
\end{equation}
\end{lemma}

\begin{proof}
Pair each $\coordScope\subseteq\activeCoordinates\setminus\{\coordinate\}$ with $\coordScope\cup\{\coordinate\}$.
Only $\coordScope$ with $|\coordScope|<\scopeSize$ can contribute to a child potential.  %
Let $\uncertifiedSliceCount(\coordScope)$ be the number of labels $\coordinateValue$ for which $\coordScope$ remains uncertified in $\slice{\certificateTable}{\coordinate}{\coordinateValue}$.

If $\coordScope$ is certified in \certificateTable, priority rule (i) certifies it in every slice, so $\uncertifiedSliceCount(\coordScope)=0$.
If $\coordScope$ is uncertified but $\coordScope\cup\{\coordinate\}$ is certified, the longer nogood has one value at $\coordinate$ and descends in that exact slice; hence $\uncertifiedSliceCount(\coordScope)\le\localDomainSize{\coordinate}-1$.
If both scopes are uncertified, the trivial bound $\uncertifiedSliceCount(\coordScope)\le\localDomainSize{\coordinate}$ applies.
Since $\localDomainSize{\coordinate}\le2(\localDomainSize{\coordinate}-1)$ for $\localDomainSize{\coordinate}\ge2$, all cases satisfy
\[
 \uncertifiedSliceCount(\coordScope)\le(\localDomainSize{\coordinate}-1)\bigl(
   \indicator{\coordScope\text{ is uncertified}}
   +\indicator{\coordScope\cup\{\coordinate\}\text{ is uncertified and }
              |\coordScope\cup\{\coordinate\}|<\scopeSize}
 \bigr).
\]

If $|\coordScope|=\scopeSize-1$, the longer scope has size $\scopeSize$ and is certified by hypothesis, so the second case applies at the truncation boundary.  %
Summing over $\coordScope$ counts every old uncertified scope of size below $\scopeSize$ exactly once on the right and every child-uncertified scope once on the left.
This proves \eqref{eq:q-slice}; averaging proves \eqref{eq:q-contraction}.
\end{proof}

\subsection{The Replay Algorithm}

Initialize $\initialCertificateTable$ by storing the oracle's nogood on every $\scopeSize$-subset and no entry on a smaller scope.
Thus
\begin{equation}
 \initialPotential
  \defeq \potential{\coordinates}{\initialCertificateTable}
  =\sum_{\indexJ=0}^{\scopeSize-1}\binom{\numCoordinates}{\indexJ}.
 \label{eq:initial-potential}
\end{equation}
Fix an order $\coordinate_1,\ldots,\coordinate_{\numCoordinates}$ of $\coordinates$ and set
\begin{equation}
 \replayBudget\defeq
 \floor{\log_{\alphabetSize/(\alphabetSize-1)}\initialPotential}.
 \label{eq:replay-budget}
\end{equation}
For each $\exceptionSet\subseteq[\numCoordinates]$ with $|\exceptionSet|\le\min\{\replayBudget,\numCoordinates\}$, run the independent replay in \Cref{alg:replay}.
Ties between minimum-potential labels use the fixed order on the current coordinate domain.

\begin{algorithm}[t]
\caption{Replay of an exception set \exceptionSet}
\label{alg:replay}
\begin{algorithmic}[1]
\State $\activeCoordinates\gets\coordinates$;
       $\certificateTable\gets\initialCertificateTable$
\For{$\indexI=1,\ldots,\numCoordinates$}
  \For{$\coordinateValue\in\domain_{\coordinate_\indexI}$}
    \State construct $\slice{\certificateTable}{\coordinate_\indexI}{\coordinateValue}$ and its potential
  \EndFor
  \State let $\prediction_\indexI$ be the first minimum-potential label
  \If{$\indexI\notin\exceptionSet$}
    \State $\domain^{\exceptionSet}_{\coordinate_\indexI}
           \gets\domain_{\coordinate_\indexI}\setminus\{\prediction_\indexI\}$
    \State $\certificateTable\gets
           \projection{\coordinate_\indexI}{\certificateTable}$
  \Else
    \State $\domain^{\exceptionSet}_{\coordinate_\indexI}\gets\{\prediction_\indexI\}$
    \State $\certificateTable\gets
           \slice{\certificateTable}{\coordinate_\indexI}{\prediction_\indexI}$
  \EndIf
  \State $\activeCoordinates\gets
         \activeCoordinates\setminus\{\coordinate_\indexI\}$
\EndFor
\State \Return $\exclbox_{\exceptionSet}
       =\prod_{\coordinate\in\coordinates}\domain^{\exceptionSet}_\coordinate$
\end{algorithmic}
\end{algorithm}

\begin{lemma}[Disjoint coverage]
\label{lem:replay-coverage}
The boxes produced by \Cref{alg:replay} over all enumerated exception sets are pairwise disjoint in $\domainProduct{\vertices}$ and cover $\currentCode$.
\end{lemma}

\begin{proof}
Fix $\targetString\in\currentCode$.
Define a path through the scan and an exception set $\exceptionSet_{\targetString}$.
At step $\indexI$, compute the same minimum label $\prediction_\indexI$ as the replay.
If $\targetString(\coordinate_\indexI)=\prediction_\indexI$, put $\indexI$ in $\exceptionSet_{\targetString}$ and take the exact-$\prediction_\indexI$ slice update.
Otherwise, take the projection update.

For the analysis only, maintain the matching implicit code: take an exact slice in the first case and a projection in the second.
The unprocessed suffix of $\targetString$ always belongs to this code.
By \Cref{lem:update-soundness}, the explicit table stays sound for a nonempty code.
The unique word on the empty scope is a nogood exactly when the code is empty.
Hence the table cannot store an empty-scope nogood, and the current potential is at least one.

Projection steps do not increase the potential by \eqref{eq:projection-potential}.
Each exact-slice step multiplies it by at most $(\localDomainSize{\coordinate_\indexI}-1)/\localDomainSize{\coordinate_\indexI} \le(\alphabetSize-1)/\alphabetSize$ due to \eqref{eq:q-contraction}.
It follows that
\[
  1\le
  \left(\frac{\alphabetSize-1}{\alphabetSize}\right)^{
      |\exceptionSet_{\targetString}|}\initialPotential,
\]
and therefore $|\exceptionSet_{\targetString}|\le\replayBudget$.
The algorithm enumerates this set.

Its replay is identical to the path just defined: every table operation, potential, tie break, and label $\prediction_\indexI$ is a deterministic function of the initial table and the exception membership decisions already read.
If $\indexI\notin\exceptionSet_{\targetString}$, then $\targetString(\coordinate_\indexI)\ne\prediction_\indexI$, so it belongs to the side $\domain_{\coordinate_\indexI}\setminus\{\prediction_\indexI\}$.
If $\indexI\in\exceptionSet_{\targetString}$, then $\targetString(\coordinate_\indexI)=\prediction_\indexI$, so it belongs to the singleton side $\{\prediction_\indexI\}$.
Thus $\targetString$ belongs to the replayed box.

For disjointness, take distinct exception sets $\exceptionSet$ and $\exceptionSet'$, and let $\indexI$ be their first differing position.
Their earlier membership decisions agree, so their replay states and chosen label $\prediction_\indexI$ agree.
At $\coordinate_\indexI$, one box has side $\{\prediction_\indexI\}$ and the other has side $\domain_{\coordinate_\indexI}\setminus\{\prediction_\indexI\}$.
These sides are disjoint, so the two boxes are disjoint in the full product.
Intersecting the boxes with $\currentCode$ therefore partitions $\currentCode$.
\end{proof}

\subsection{Size and Construction Time}

Let
\[
 \tableDomainCount
   \defeq\sum_{\indexJ=0}^{\scopeSize}\binom{\numVertices}{\indexJ}.
\]
Each subset of at most $\scopeSize$ coordinates can be encoded by listing its indices in increasing order and padding with zeros to length $\scopeSize$.
Each entry has $\numVertices+1$ possible values, so
\[
 \initialPotential\le\tableDomainCount\le(\numVertices+1)^{\scopeSize}.
\]
Since $\log(\alphabetSize/(\alphabetSize-1))\geq1/\alphabetSize$, \eqref{eq:replay-budget} gives
\[
 \replayBudget=\bigO(\alphabetSize\scopeSize\log(\numVertices+1)).
\]

Similarly, each exception set can be encoded by listing its positions in increasing order and padding with zeros to length $\replayBudget$.
There are at most $(\numVertices+1)^{\replayBudget}$ such lists, so the number of replays, and hence of boxes, is at most this bound.
Consequently,
\begin{equation}
 \begin{aligned}
  |\boxFamily|
    &\le \sum_{\indexJ=0}^{\min\{\replayBudget,\numVertices\}}
          \binom{\numVertices}{\indexJ}
     \le (\numVertices+1)^{\replayBudget}\\
    &=\exp\!\left(\bigO(\alphabetSize\scopeSize\log^2(\numVertices+1))\right).
 \end{aligned}
 \label{eq:replay-count}
\end{equation}

Let $N$ be the full input size, and let $\oracleTime(N)$ bound the time per oracle call.
The initial table requires $\binom{\numVertices}{\scopeSize}$ oracle calls.
With a materialized table indexed by scopes, each replay can scan all $\tableDomainCount$ possible entries for each of \numVertices coordinates and $\alphabetSize$ candidate slices, copying words of length at most $\scopeSize$.
Thus the construction takes
\[
 \binom{\numVertices}{\scopeSize}\oracleTime(N)
 +(\numVertices+1)^{\replayBudget}\cdot
   \bigO(\alphabetSize\numVertices\tableDomainCount\scopeSize)
\]
time, up to polynomial-bit exact arithmetic.
For a polynomial-time nogood oracle, this is
$\exp(\bigO(\alphabetSize\scopeSize\log^2(\numVertices+1)))$,
up to polynomial factors in the input size.
Together with \Cref{lem:replay-coverage}, this proves \Cref{thm:domainReduction}.

\begin{remark}[Size of domain-reducing covers]
\label{rem:box-cover-lower-bound}
A quasipolynomial number of boxes can be necessary even when
$\alphabetSize=3$ and $\scopeSize=2$.
Indeed, there are partial binary classes on $\numCoordinates$
coordinates of VC dimension one for which every family of total
binary words containing an extension of each partial word has
size $\numCoordinates^{\Omega(\log\numCoordinates)}$
\citep[proof of Theorem~2.4]{AHMW26uniformConvergenceOptimalRateScale}.
Replace every undefined value by $2$ to obtain a ternary code.
Every pair of coordinates has a nogood, since otherwise the
original partial class would shatter that pair.
By \citet*[Lemma~34]{HMW24listSampleCompression}, a cover of this
code by $t$ boxes with sides of size at most two gives a family
of at most $2\numCoordinates t$ total binary words extending
all members of the partial class.
Thus, every such box cover has size
$\numCoordinates^{\Omega(\log\numCoordinates)}$, even without
requiring the boxes to be disjoint.
\end{remark}

\section{Finding Nonextendable Partial Colorings}\label{sec:nogoods}

In this section, we prove that for a graph $\graph$ of diameter at most 2 and every subset $\subvertices \subseteq \vertices$ of size $\nogoodLength$, there is a coloring of the vertices of $\subvertices$ that cannot be extended to a proper 3-coloring of all vertices $\vertices$ in $\graph$.
Further, such a partial coloring/nogood can be found efficiently.

\thmnogoodFinder*

Throughout this section, assume $\numVertices\geq8$ and use $\colors=\{0,1,2\}$.
Let $\nogoodBase = \ceil{\log_4(\numVertices+1)}$ and $\nogoodLength = 5\nogoodBase - 2$.
Then, we have $4^\nogoodBase > \numVertices$, $\nogoodBase \in \bigO(\log\numVertices)$  %
and $\nogoodLength \leq \numVertices$.
Further, we define the \emph{chain length} $\chainLength = 2\nogoodBase - 2$, the \emph{variable positions} $\variablePositions = \{2\indexI \mid \indexI \in [\nogoodBase-1]\} \cup \{1\} = \{1,2,4,6,\dots,\chainLength\}$, thus $\abs{\variablePositions} = \nogoodBase$, and the \emph{fixed positions} $\fixedPositions = [\chainLength] \setminus \variablePositions = \{3,5,\dots,\chainLength - 1\}$, and therefore $\abs{\fixedPositions} = \nogoodBase - 2$.
For two distinct colors $\colorone, \colortwo \in \colors$, let $\colorone \fold \colortwo$ be the unique element of $\colors \setminus \{\colorone, \colortwo\}$; we call this operation the \emph{fold}.

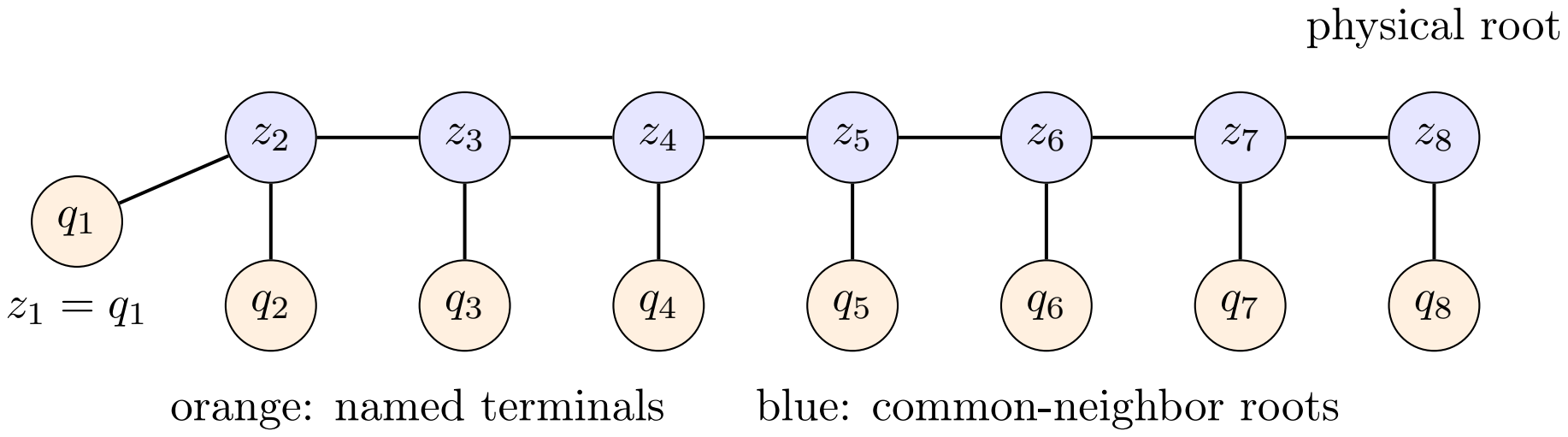
\begin{figure}[t]
  \centering
  \begin{tikzpicture}
    \node[foldTerminal] (q1) at (0,0) {$\terminal_1$};
    \foreach \foldPosition in {2,...,8} {
      \node[foldRoot] (z\foldPosition)
        at ({1.5*(\foldPosition-1)},0.65) {$\chainroot_{\foldPosition}$};
      \node[foldTerminal] (q\foldPosition)
        at ({1.5*(\foldPosition-1)},-0.65) {$\terminal_{\foldPosition}$};
      \draw[foldEdge] (z\foldPosition) -- (q\foldPosition);
      \ifnum\foldPosition=2\relax
        \draw[foldEdge] (q1) -- (z2);
      \else
        \pgfmathtruncatemacro{\previousFoldPosition}{\foldPosition-1}
        \draw[foldEdge] (z\previousFoldPosition) -- (z\foldPosition);
      \fi
    }
    \node[font=\small,below=1mm of q1]
      {$\chainroot_1=\terminal_1$};
    \node[font=\small,above=2mm of z8] {physical root};
    \node[font=\small,align=center] at (5.25,-1.45)
      {orange: named terminals\qquad blue: common-neighbor roots};
  \end{tikzpicture}
  \caption{A connector chain with eight terminals.}
  \label{fig:connector-chain}
\end{figure}

\subsection{Forced Folds}

  For a sequence of terminals $\terminals$, we define a \emph{connector chain} $\chainroots$ of common neighbors 
  by $\chainroot_1 = \terminal_1$ and $\chainroot_\indexI$ is adjacent to $\chainroot_{\indexI-1}$ and $\terminal_\indexI$ for all $\indexI \in [2,\terminalIndex]$.
  We call $\chainroot_\indexI$ the \emph{root} of $\terminal_\indexI$, and $\chainroot_\terminalIndex$ the root of the chain, or simply \emph{chain root}.
  An example of a connector chain is shown in \Cref{fig:connector-chain}.
  Please observe that this is not a simple path alternating terminals and neighbors, but instead connects the neighbors directly, with the terminals as leaves.
  Therefore, it is not necessarily true for every sequence of terminals $\terminals$ that a connector chain exists.
  It might also be that the $\indexI$-th terminal is adjacent to the $(\indexI-1)$-th root, in which case we can create a nogood more easily.

  We first assume that all connector chains are well-formed. 
  The idea of connector chains is that a fixed coloring of the terminals can propagate through the roots and fix their colors as well. 
  This only works if the terminal of a root and the preceding root always have different colors, that is, their fold is always defined.
  We quickly show that a defined fold implies a forced color for all roots, and for the chain root in particular.
  For a partial coloring $\rest\coloring\subvertices$ of the terminals, define its successive fold values by
  \[
    \foldValue_1(\rest\coloring\subvertices)=\colterminal{1},
    \qquad
    \foldValue_\indexI(\rest\coloring\subvertices)
      =\foldValue_{\indexI-1}(\rest\coloring\subvertices)\fold\colterminal{\indexI},
  \]
  whenever the two input colors at each step differ.
  Here, $\fold$ is the fold operation defined above.
  These values depend only on the terminal colors.

  \begin{lemma}[Connector Forcing]\label{lem:connector-forcing}
    Let $\chainroots$ be a connector chain for $\terminals$.
    If the fold values of $\rest\coloring\subvertices$ are defined through position $\indexI$, every proper extension $\coloring$ satisfies
    \[
      \coloring(\chainroot_\indexI)=\foldValue_\indexI(\rest\coloring\subvertices).
    \]
  \end{lemma}
  \begin{proof}
    The claim holds at the first position, because $\chainroot_1=\terminal_1$.
    At each subsequent position, the preceding root and the new terminal have different colors, so their common neighbor must take the third color.
    Induction gives the claimed value at every root.
    If one graph vertex occurs as several roots, every occurrence must satisfy this same conclusion; incompatible requirements already rule out a proper extension.
  \end{proof}
  
  Now we will argue about certain patterns of terminal colorings that make every fold defined, and thus induce a color for all roots, especially the root of the chain.
  We give two patterns, one of which forces a certain color on the chain root, and one of which prohibits a certain color on the chain root.
  We call the colors $1, 2$ \emph{nonzero}.

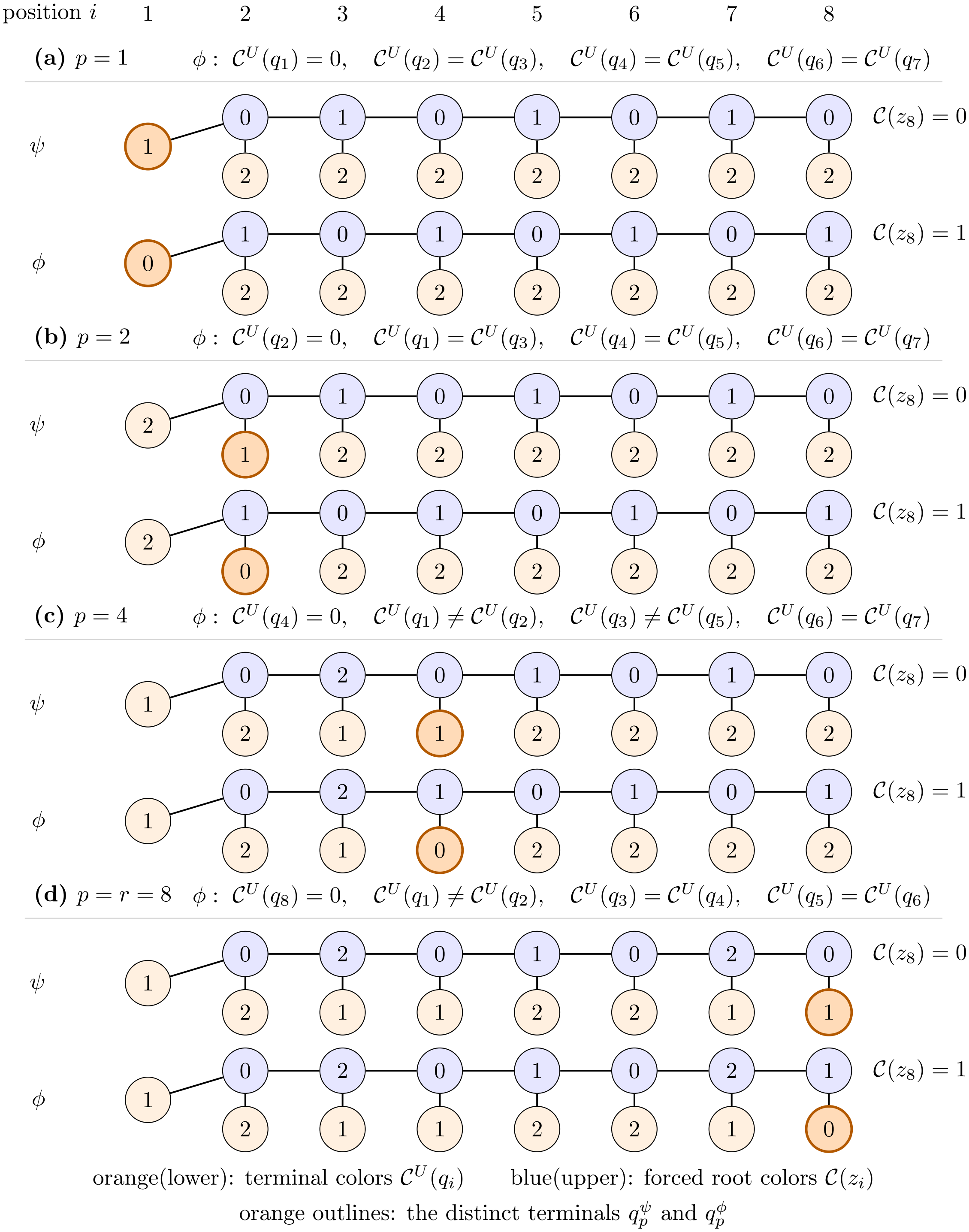
\begin{figure}[p]
  \centering
  \begin{tikzpicture}[
    caseHeading/.style={anchor=west,font=\small\bfseries},
    patternHeading/.style={anchor=west,font=\small}
  ]
    \node[foldRowLabel] at (-0.65,2.05) {position $\indexI$};
    \foreach \foldPosition in {1,...,8} {
      \node[font=\small] at ({1.5*(\foldPosition-1)},2.05)
        {$\foldPosition$};
    }

    \begin{scope}
      \node[caseHeading] at (-1.9,1.35) {(a) $\position=1$};
      \node[patternHeading] at (0.55,1.35)
        {$\firstName:\ \colterminal{1}=0,\quad \colterminal{2}=\colterminal{3},\quad
          \colterminal{4}=\colterminal{5},\quad \colterminal{6}=\colterminal{7}$};
      \draw[gray!35] (-1.9,1.0) -- (12.25,1.0);
      \drawColoredFold{firstTau}{\secondName}{1}{
        1/1/1, 2/2/0, 3/2/1, 4/2/0, 5/2/1, 6/2/0, 7/2/1, 8/2/0}
      \begin{scope}[yshift=-1.8cm]
        \drawColoredFold{firstSigma}{\firstName}{1}{
          1/0/0, 2/2/1, 3/2/0, 4/2/1, 5/2/0, 6/2/1, 7/2/0, 8/2/1}
      \end{scope}
    \end{scope}

    \begin{scope}[yshift=-4.3cm]
      \node[caseHeading] at (-1.9,1.35) {(b) $\position=2$};
      \node[patternHeading] at (0.55,1.35)
        {$\firstName:\ \colterminal{2}=0,\quad \colterminal{1}=\colterminal{3},\quad
          \colterminal{4}=\colterminal{5},\quad \colterminal{6}=\colterminal{7}$};
      \draw[gray!35] (-1.9,1.0) -- (12.25,1.0);
      \drawColoredFold{secondTau}{\secondName}{2}{
        1/2/2, 2/1/0, 3/2/1, 4/2/0, 5/2/1, 6/2/0, 7/2/1, 8/2/0}
      \begin{scope}[yshift=-1.8cm]
        \drawColoredFold{secondSigma}{\firstName}{2}{
          1/2/2, 2/0/1, 3/2/0, 4/2/1, 5/2/0, 6/2/1, 7/2/0, 8/2/1}
      \end{scope}
    \end{scope}

    \begin{scope}[yshift=-8.6cm]
      \node[caseHeading] at (-1.9,1.35) {(c) $\position=4$};
      \node[patternHeading] at (0.55,1.35)
        {$\firstName:\ \colterminal{4}=0,\quad \colterminal{1}\ne\colterminal{2},\quad
          \colterminal{3}\ne\colterminal{5},\quad \colterminal{6}=\colterminal{7}$};
      \draw[gray!35] (-1.9,1.0) -- (12.25,1.0);
      \drawColoredFold{internalTau}{\secondName}{4}{
        1/1/1, 2/2/0, 3/1/2, 4/1/0, 5/2/1, 6/2/0, 7/2/1, 8/2/0}
      \begin{scope}[yshift=-1.8cm]
        \drawColoredFold{internalSigma}{\firstName}{4}{
          1/1/1, 2/2/0, 3/1/2, 4/0/1, 5/2/0, 6/2/1, 7/2/0, 8/2/1}
      \end{scope}
    \end{scope}

    \begin{scope}[yshift=-12.9cm]
      \node[caseHeading] at (-1.9,1.35) {(d) $\position=\chainLength=8$};
      \node[patternHeading] at (0.55,1.35)
        {$\firstName:\ \colterminal{8}=0,\quad \colterminal{1}\ne\colterminal{2},\quad
          \colterminal{3}=\colterminal{4},\quad \colterminal{5}=\colterminal{6}$};
      \draw[gray!35] (-1.9,1.0) -- (12.25,1.0);
      \drawColoredFold{lastTau}{\secondName}{8}{
        1/1/1, 2/2/0, 3/1/2, 4/1/0, 5/2/1, 6/2/0, 7/1/2, 8/1/0}
      \begin{scope}[yshift=-1.8cm]
        \drawColoredFold{lastSigma}{\firstName}{8}{
          1/1/1, 2/2/0, 3/1/2, 4/1/0, 5/2/1, 6/2/0, 7/1/2, 8/0/1}
      \end{scope}
    \end{scope}

    \node[font=\small,align=center] at (5.175,-16.2)
      {orange(lower): terminal colors $\colterminal{\indexI}$\qquad
       blue(upper): forced root colors $\colroot{\indexI}$\\[0.35em]
       orange outlines: the distinct terminals
       $\terminal_\position^{\secondName}$ and $\terminal_\position^{\firstName}$};
  \end{tikzpicture}
  \caption{The four cases with one zero of \Cref{lem:foldpatterns}(b), each compared with a compatible chain with only nonzero terminal colors on eight terminals.
  Each heading states the conditions for the $\firstName$-chain; panel (c) illustrates an internal even position.
  Numerals are coloring values; fills distinguish vertex roles.
  The first vertex is both $\terminal_1$ and $\chainroot_1$.
  Shared terminals are drawn once in each chain, with the same color.
  The final forced colors disagree, so a common chain root gives a nonextendable partial coloring.}
  \label{fig:fold-pattern-examples}
\end{figure}

  \begin{lemma}[Fold patterns]\label{lem:foldpatterns}
    For any terminal sequence of even length $\chainLength$, the following terminal color assignments $\rest\coloring\subvertices$ make every fold defined.
    In any proper extension $\coloring$ of $\rest\coloring\subvertices$, the first pattern forces the chain root to color 0, and the second pattern forces the chain root to a nonzero color.
    Empty ranges of equalities impose no condition.
    \begin{enumerate}[label=(\alph*)]
      \item If every terminal color is nonzero and
      \begin{equation*}
        \colterminal{1}\ne\colterminal{2},
        \qquad
        \colterminal{3}=\colterminal{4},\quad
        \colterminal{5}=\colterminal{6},\quad\ldots,\quad
        \colterminal{\chainLength-1}=\colterminal{\chainLength},
        \label{eq:pattern-zero}
      \end{equation*}
      then $\coloring(\chainroot_{\chainLength}) = 0$.
      The analogous pattern on an odd-length prefix leaves one nonzero color unpaired and can be chosen to produce either nonzero fold value.

      \item Fix a variable position $\position\in\variablePositions$, set $\colterminal{\position}=0$, and make every other terminal color nonzero.
      Impose the corresponding conditions below:
      \begingroup\small
      \begin{align*}
        \position=1:
          &\quad \colterminal{2}=\colterminal{3},
          \ \colterminal{4}=\colterminal{5},\ldots,
          \colterminal{\chainLength-2}=\colterminal{\chainLength-1};\\
        \position=2<\chainLength:
          &\quad \colterminal{1}=\colterminal{3},
          \ \colterminal{4}=\colterminal{5},\ldots,
          \colterminal{\chainLength-2}=\colterminal{\chainLength-1};\\
        4 \leq \position<\chainLength,\ \position\text{ even}:
          &\quad \colterminal{1}\ne\colterminal{2},
          \ \colterminal{3}=\colterminal{4},\ldots,
          \colterminal{\position-3}=\colterminal{\position-2},\\%
          &\quad \colterminal{\position-1}\ne\colterminal{\position+1},
          \quad
          \colterminal{\position+2}=\colterminal{\position+3},\ldots,
          \colterminal{\chainLength-2}=\colterminal{\chainLength-1};\\
        4 \leq \position=\chainLength:
          &\quad \colterminal{1}\ne\colterminal{2},
          \ \colterminal{3}=\colterminal{4},\ldots,
          \colterminal{\chainLength-3}=\colterminal{\chainLength-2}.
      \end{align*}
      \endgroup
      When $\position=\chainLength=2$, $\colterminal{1}$ is an arbitrary nonzero color, with no further condition.
      In every case $\coloring(\chainroot_{\chainLength}) \in \{1,2\}$.
    \end{enumerate}
  \end{lemma}
  \Cref{fig:fold-pattern-examples} illustrates both patterns:
  in each panel, the upper chain illustrates part (a) of
  \Cref{lem:foldpatterns}, and the lower chain illustrates
  one of the cases in part (b).
  \begin{proof}[Proof (of \Cref{lem:foldpatterns})]
    For part (a), we have $\terminal_1 = \chainroot_1$, and thus the two ancestors $\chainroot_1$ and $\terminal_2$ of $\chainroot_2$ have different nonzero colors, forcing $\coloring(\chainroot_2) = 0$.
    Now we can proceed by induction. 
    For even $\indexI$, assume $\coloring(\chainroot_\indexI) = 0$ is forced, and $\colterminal{\indexI+1}=\colterminal{\indexI+2}$ is the same nonzero color $\colorone$.
    Then, $\coloring(\chainroot_{\indexI+1})$ is the fold of $0$ and $\colorone$, which is the other nonzero color $\colortwo = 3 - \colorone \neq \colorone$.
    The color of $\chainroot_{\indexI+2}$ is induced by its ancestors $\chainroot_{\indexI+1}$ and $\terminal_{\indexI+2}$ as the fold of $\colortwo$ and $\colterminal{\indexI+2} = \colorone$, thus $\coloring(\chainroot_{\indexI+2}) = 0$.
    As the conditions hold throughout the chain and $\chainLength$ is even, we have $\coloring(\chainroot_{\chainLength}) = 0$.

    For part (b), we employ the same strategy of inductively following the coloring through two chain roots.
    Essentially, at position $\position$ we observe a flip in this process, shifting the $0$-colored chain roots to the odd positions, yielding a nonzero color at the final, even position $\chainLength$.
    The key argument is that at any variable position, the other color in the fold will be nonzero, thus the fold is defined.

    More precisely, if $\position=1$, the first root has color $0$.
    Each equal nonzero pair at positions $(2,3),(4,5),\dots$ returns the fold to $0$, and the last, unpaired nonzero terminal gives a nonzero final value.
    If $\position=2<\chainLength$, the colors at positions 1 and 3 agree.
    Folding the first of them with the zero at position 2 gives the other nonzero color, and folding with the color at position 3 returns to $0$.
    The remaining equal pairs and the last unpaired terminal work as in the first case.

    If $4\leq\position<\chainLength$ is even, part (a) leaves color $0$ at position $\position-2$.
    Write $\colorone=\colterminal{\position-1}$.
    The next two folds, with $\colorone$ and then $0$, leave the value $\colorone$ at position $\position$.
    The prescribed inequality at position $\position+1$ therefore makes that fold defined and returns its value to $0$.
    The equal pairs after this position again leave an unpaired nonzero final value.
    This case is illustrated in \Cref{fig:fold-pattern-examples}(c), with $\position=4$.

    Finally, if $\position=\chainLength>2$, part (a) gives color $0$ at position $\chainLength-2$.
    The final two inputs are a nonzero color and then $0$, so the final value is nonzero.
    For $\position=\chainLength=2$, the fold of the first nonzero color and $0$ is also nonzero.
    Every fold used in these cases has distinct inputs.
  \end{proof}

  \Cref{fig:fold-pattern-examples} shows a pair of compatible partial colorings for each case of \Cref{lem:foldpatterns}(b).
  In each pair, the forced colors of the final roots differ.
  The next part of the proof finds two chains with a common root to which such patterns can be applied.

\subsection{Overlapping Fold Patterns}

We now prove this section's main theorem.

  \begin{proof}[Proof (of \Cref{thm:nogoodfinder})]  %
  Let $\graph$ have diameter at most 2, let $\colors=\{0,1,2\}$, and use
  $\nogoodBase=\ceil{\log_4(\numVertices+1)}\geq2$,
  $\nogoodLength=5\nogoodBase-2$, and $\chainLength=2\nogoodBase-2$.
  The variable and fixed positions have sizes $\nogoodBase$ and $\nogoodBase-2$, respectively.

  Let $\subvertices$ be a specified set of
  $5\nogoodBase-2$ vertices.
  If $\graph[\subvertices]$ contains an edge, the
  all-$1$ word on $\subvertices$ is a nogood, as it assigns the color 1 to both ends of that edge.  
  We may therefore assume that $\subvertices$ is independent.  %

  For each $\position\in\variablePositions$, reserve a private pool of four vertices of
  $\subvertices$.  For each $\position\in\fixedPositions$, reserve one fixed vertex.  The pools
  and fixed vertices are mutually disjoint, and they use exactly
  \[
    4|\variablePositions|+|\fixedPositions|
    =4\nogoodBase+(\nogoodBase-2)
    =5\nogoodBase-2
  \]
  vertices.  A name  %
  $\firstName\in[4]^{\variablePositions}$ determines an ordered support
  \[
    (\terminal_1^{\firstName},\ldots,
    \terminal_{\chainLength}^{\firstName})\colon
  \]
  at a variable position it chooses the indicated member of that position's pool;
  at a fixed position every name uses the fixed vertex.  The terminals within
  one support are pairwise distinct.  The set of names is
  $\chainNames=[4]^{\variablePositions}$, so
  \[
        |\chainNames|=4^{\nogoodBase}>\numVertices.
  \]

  \paragraph{Constructing the chains.}
  We attempt to construct a connector chain for each name, in a fixed order.
  Suppose we have constructed a prefix through position $\indexI-1$, with current root $\chainroot_{\indexI-1}^{\firstName}$, and want to add terminal $\terminal_\indexI^{\firstName}$.
  The current root and the new terminal are distinct: the first root is a different terminal, and every later root is adjacent to a terminal and hence lies outside $\subvertices$.
  We can color these terminals to force the root and the new terminal to have the same color.
  If the prefix has even length, part (a) of \Cref{lem:foldpatterns} forces its root to receive color $0$; assign the new terminal color $0$.
  If the prefix has odd length, use the odd-length pattern to force either nonzero root color, and assign the new terminal that same color.
  The prefix of length one simply consists of its first terminal.
  Extend this partial assignment to $\subvertices$ by giving every unused terminal color 1.

  If the current root and the new terminal are adjacent, this assignment cannot extend to a proper coloring, so we have the required partial coloring and stop.
  Otherwise, the diameter condition supplies a common neighbor.
  We choose the first such neighbor in the fixed vertex order as $\chainroot_\indexI^{\firstName}$ and continue.
  All these choices take place in the original graph.
  We never need to test whether one of the partial colorings actually extends: any extension would have the forced colors by \Cref{lem:connector-forcing}.

  \paragraph{Two chains with the same root.}
  Suppose that every named chain is completed.
  There are $4^{\nogoodBase}>\numVertices$ names and only $\numVertices$ possible final roots.
  Hence, two distinct names $\firstName,\secondName$ satisfy
  \[
    \chainroot_\chainLength^{\firstName}
      =\chainroot_\chainLength^{\secondName}.
  \]
  
  Choose a variable position $\position$ at which they select different terminals.
  Give $\terminal_\position^{\firstName}$ color $0$, and give every other terminal a nonzero color.
  We want the $\secondName$-chain to satisfy part (a) of \Cref{lem:foldpatterns}, and the $\firstName$-chain to satisfy part (b) for position $\position$.
  The former would force its final root to color $0$, and the latter would force the same vertex to a nonzero color.
  \Cref{fig:fold-pattern-examples} illustrates the desired
  terminal assignments: they agree on shared terminals but
  force different colors at the final roots.

  It remains to show that we can satisfy both sets of conditions on their shared terminals.
  First suppose the names differ only at position $\position$.
  Write $\terminal_\indexI$ for a shared terminal.
  On the terminals that should receive nonzero colors, draw an auxiliary graph with an equality edge for each required equality and an inequality edge for each required inequality.
  Each pattern contributes a matching.
  Suppress duplicate edges with the same requirement.  %
  The resulting components, also shown in \Cref{fig:overlap-components}, are as follows:
  \begin{enumerate}[label=(\roman*)]
    \item If $\position=1$, there is one path in the order
      $\terminal_1^{\secondName},\terminal_2,\terminal_3,\dots,\terminal_\chainLength$.
      Its first edge is an inequality and every later edge is an equality.
    \item If $\position=2<\chainLength$, there is one path in the order
      $\terminal_2^{\secondName},\terminal_1,\terminal_3,\dots,\terminal_\chainLength$.
      Again, only its first edge is an inequality.
    \item If $4\leq\position<\chainLength$ is even, the prefix consists of the inequality edge $\terminal_1\terminal_2$ and the equality edges
      $\terminal_3\terminal_4,\dots,\terminal_{\position-3}\terminal_{\position-2}$.
      The remaining component is the path
      $\terminal_\position^{\secondName},\terminal_{\position-1},\terminal_{\position+1},\dots,\terminal_\chainLength$.
      Its second edge is an inequality and all its other edges are equalities.
    \item If $\position=\chainLength>2$, the prefix has the same matching as in part (a), through position $\chainLength-2$.
      The last component is the equality edge $\terminal_{\chainLength-1}\terminal_\chainLength^{\secondName}$.
      If $\position=\chainLength=2$, there is only the inequality edge $\terminal_1\terminal_2^{\secondName}$.
  \end{enumerate}

  If the names differ at more variable positions, the terminals at those positions split into distinct vertices belonging to the respective chains.
  On the paths shown in \Cref{fig:overlap-components},  %
  this can only break a path into smaller components.
  A duplicated edge in the shared matching may become two edges with a common endpoint, or two disjoint edges; it still gives no cycle.
  Thus, the auxiliary graph remains a forest.
  Assign color 1 to one vertex of each component, and propagate the colors along its edges, keeping the color across an equality and switching between 1 and 2 across an inequality.
  The absence of cycles makes all these assignments consistent.
  Give any unused terminals color 1.

  This defines one partial coloring on all of $\subvertices$ satisfying both patterns.
  By \Cref{lem:connector-forcing,lem:foldpatterns}, any proper extension would give the common final root both color $0$ and a nonzero color.
  Hence, no proper extension exists.

\begin{figure}[t]
  \centering
  \resizebox{\textwidth}{!}{%
  \begin{tikzpicture}[
    x=1cm,
    y=0.92cm,
    terminal/.style={draw,circle,minimum size=7mm,inner sep=0pt,
                     fill=white,font=\scriptsize},
    split terminal/.style={terminal,fill=orange!16},
    equal edge/.style={draw=blue!65!black,line width=0.75pt},
    unequal edge/.style={draw=red!70!black,dashed,line width=0.85pt},
    case label/.style={anchor=east,font=\small},
    column label/.style={font=\small\bfseries,align=center},
    continuation/.style={fill=white,inner sep=1.2pt,font=\scriptsize}
  ]
    \node[case label] at (0.25,4.25) {$\position$};
    \node[column label] at (3.75,4.25) {shared matching components};
    \node[column label] at (10.25,4.25)
      {component containing $\terminal_\position^{\secondName}$};
    \draw[gray!35] (-0.25,3.83) -- (13.5,3.83);
    \draw[gray!25] (7,-0.6) -- (7,4.6);

    \node[case label] at (0.25,3.25) {$1$};
    \node[font=\small] at (3.75,3.25) {$\varnothing$};
    \node[split terminal] (one-a) at (7.5,3.25)
      {$\terminal_1^{\secondName}$};
    \node[terminal] (one-b) at (8.5,3.25) {$\terminal_2$};
    \node[terminal] (one-c) at (9.5,3.25) {$\terminal_3$};
    \node[terminal] (one-d) at (10.5,3.25) {$\terminal_4$};
    \node[terminal] (one-e) at (12,3.25)
      {$\terminal_{\chainLength-1}$};
    \node[terminal] (one-f) at (13,3.25)
      {$\terminal_{\chainLength}$};
    \draw[unequal edge] (one-a) -- (one-b);
    \draw[equal edge] (one-b) -- (one-c) -- (one-d);
    \draw[equal edge] (one-d) --
      node[continuation] {$\cdots$} (one-e) -- (one-f);

    \node[case label] at (0.25,2.15) {$2$};
    \node[font=\small] at (3.75,2.15) {$\varnothing$};
    \node[split terminal] (two-a) at (7.5,2.15)
      {$\terminal_2^{\secondName}$};
    \node[terminal] (two-b) at (8.5,2.15) {$\terminal_1$};
    \node[terminal] (two-c) at (9.5,2.15) {$\terminal_3$};
    \node[terminal] (two-d) at (10.5,2.15) {$\terminal_4$};
    \node[terminal] (two-e) at (12,2.15)
      {$\terminal_{\chainLength-1}$};
    \node[terminal] (two-f) at (13,2.15)
      {$\terminal_{\chainLength}$};
    \draw[unequal edge] (two-a) -- (two-b);
    \draw[equal edge] (two-b) -- (two-c) -- (two-d);
    \draw[equal edge] (two-d) --
      node[continuation] {$\cdots$} (two-e) -- (two-f);

    \node[case label] at (0.25,1.05) {$\position$};
    \node[terminal] (mid-s-a) at (1,1.05) {$\terminal_1$};
    \node[terminal] (mid-s-b) at (2,1.05) {$\terminal_2$};
    \node[terminal] (mid-s-c) at (3,1.05) {$\terminal_3$};
    \node[terminal] (mid-s-d) at (4,1.05) {$\terminal_4$};
    \node[font=\scriptsize] at (4.75,1.05) {$\cdots$};
    \node[terminal] (mid-s-e) at (5.5,1.05)
      {$\terminal_{\position-3}$};
    \node[terminal] (mid-s-f) at (6.5,1.05)
      {$\terminal_{\position-2}$};
    \draw[unequal edge] (mid-s-a) -- (mid-s-b);
    \draw[equal edge] (mid-s-c) -- (mid-s-d);
    \draw[equal edge] (mid-s-e) -- (mid-s-f);
    \node[split terminal] (mid-a) at (7.5,1.05)
      {$\terminal_\position^{\secondName}$};
    \node[terminal] (mid-b) at (8.5,1.05)
      {$\terminal_{\position-1}$};
    \node[terminal] (mid-c) at (9.5,1.05)
      {$\terminal_{\position+1}$};
    \node[terminal] (mid-d) at (10.5,1.05)
      {$\terminal_{\position+2}$};
    \node[terminal] (mid-e) at (13,1.05)
      {$\terminal_{\chainLength}$};
    \draw[equal edge] (mid-a) -- (mid-b);
    \draw[unequal edge] (mid-b) -- (mid-c);
    \draw[equal edge] (mid-c) -- (mid-d);
    \draw[equal edge] (mid-d) --
      node[continuation,pos=1/2] {$\cdots$} (mid-e);

    \node[case label] at (0.25,-0.05) {$\chainLength$};
    \node[terminal] (last-s-a) at (1,-0.05) {$\terminal_1$};
    \node[terminal] (last-s-b) at (2,-0.05) {$\terminal_2$};
    \node[terminal] (last-s-c) at (3,-0.05) {$\terminal_3$};
    \node[terminal] (last-s-d) at (4,-0.05) {$\terminal_4$};
    \node[font=\scriptsize] at (4.75,-0.05) {$\cdots$};
    \node[terminal] (last-s-e) at (5.5,-0.05)
      {$\terminal_{\chainLength-3}$};
    \node[terminal] (last-s-f) at (6.5,-0.05)
      {$\terminal_{\chainLength-2}$};
    \draw[unequal edge] (last-s-a) -- (last-s-b);
    \draw[equal edge] (last-s-c) -- (last-s-d);
    \draw[equal edge] (last-s-e) -- (last-s-f);
    \node[terminal] (last-a) at (12,-0.05)
      {$\terminal_{\chainLength-1}$};
    \node[split terminal] (last-b) at (13,-0.05)
      {$\terminal_{\chainLength}^{\secondName}$};
    \draw[equal edge] (last-a) -- (last-b);

    \draw[equal edge] (5.1,-0.82) -- (5.9,-0.82);
    \node[font=\scriptsize] at (5.5,-1.17) {equality (sign $0$)};
    \draw[unequal edge] (8.1,-0.82) -- (8.9,-0.82);
    \node[font=\scriptsize] at (8.5,-1.17) {inequality (sign $1$)};
  \end{tikzpicture}
  }%
  \caption{The auxiliary signed graph when the two names $\firstName, \secondName$ differ only at
  position $\position$.
  The left column includes every shared matching component; the right column shows the component containing the split terminal.
  The zero-colored terminal $\terminal_\position^{\firstName}$ is absent, because the signed graph contains only binary terminals.
  Empty ranges contribute no edge.
  The third row covers even $\position$ with $4 \leq \position < \chainLength$; the last row assumes $\chainLength>2$.
  For $\position=\chainLength=2$, the graph consists only of the inequality edge $\terminal_1\terminal_2^{\secondName}$.}  %
  \label{fig:overlap-components}
\end{figure}
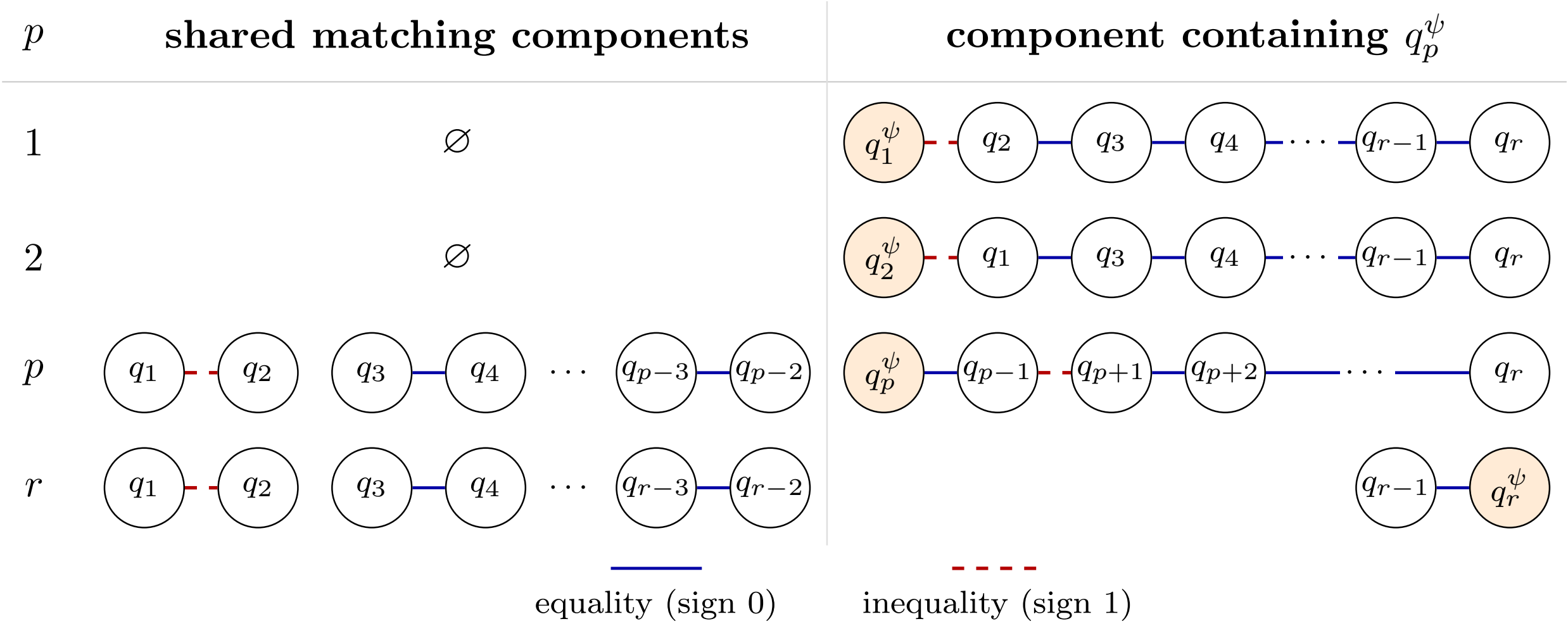

The procedure described in this proof can be done in polynomial time for a single subset.
From the definition of $\nogoodBase$, $4^{\nogoodBase}<4(\numVertices+1)$, so there are $\bigO(\numVertices)$ different names.
Each chain has $\bigO(\log \numVertices)$ positions.
With an adjacency matrix, adjacency tests take constant time and a scan finds a common neighbor in $\bigO(\numVertices)$ time.
The signed forest has $\bigO(\log \numVertices)$ edges.
Altogether, a direct implementation takes $\bigO(\numVertices^2\log\numVertices)$ time per specified subset.
\end{proof}

Note that, in the case of \ltcol, we ignore the lists while finding the nogood. 
It might well be that the computed nogood is not allowed under the lists anyway. 
This is not a problem.
Any partial coloring that cannot extend to a proper 3-coloring also cannot extend to a proper coloring respecting the lists.

\section{Counting Two-List Instances}\label{sec:counttwocol}

The domain-reduction theorem produces disjoint boxes, each of which gives an instance with at most two colors per vertex.
Decision and search on such instances reduce to \twosat, which can be solved in polynomial time.
As counting is hard even for \twosat \citep{Valiant79twoSATcountingPhard}, we need to show a little bit more here.
We therefore also use the diameter restriction to obtain a quasipolynomial algorithm for counting 3-colorings when all lists have size at most 2 (out of the 3 possible colors).

We first describe a simple propagation rule.
If a vertex has a singleton list, remove its color from the lists of all its neighbors, and repeat until no list changes.
If a list is empty, there is no proper coloring.
Otherwise, this procedure preserves all proper colorings and their count: it only removes colors that conflict with a forced color.
We keep all vertices of $\graph$, including those with singleton lists, so the diameter bound remains available.

\begin{lemma}[A forbidden pair between different lists]\label{lem:two-list-pair}
  Let $\graph$ have diameter at most 2, with nonempty lists of size at most 2 from $\colors=\{0,1,2\}$, and suppose singleton propagation has finished.
  If $\vertex$ and $\vertextwo$ have different 2-element lists, one can find in polynomial time colors $\colorone\in\clists(\vertex)$ and $\colortwo\in\clists(\vertextwo)$ such that no proper list coloring gives these vertices colors $\colorone$ and $\colortwo$, respectively.
\end{lemma}
\begin{proof}
  If $\vertex$ and $\vertextwo$ are adjacent, giving both their common list color is forbidden.
  Otherwise, let $\commonNeighbor$ be a common neighbor.
  Its list cannot be a singleton: after propagation, both 2-element lists at its neighbors would have to be the same complement of that singleton color.
  Thus, $\clists(\commonNeighbor)$ also has two elements.

  We can choose distinct colors $\colorone\in\clists(\vertex)$ and $\colortwo\in\clists(\vertextwo)$ such that
  \[
    \{\colorone,\colortwo\}=\clists(\commonNeighbor).
  \]
  To see this, the different endpoint lists share one color and have one private color each.
  If the middle list is one of the endpoint lists, choose that endpoint's private color and the shared color at the other endpoint.
  If it is the third 2-element list, choose the two private colors.
  Assigning these colors to the endpoints leaves no color for their common neighbor, so the pair is forbidden.
  Finding the common neighbor and checking the constant number of pairs takes polynomial time.
\end{proof}

\begin{lemma}[Counting two-list colorings]\label{lem:two-list-counting}
  On a graph of diameter at most 2 with $\numVertices$ vertices and lists of size at most 2 from a fixed 3-color palette, the proper list colorings can be counted in time
  \[
    \exp\!\left(\bigO(\log^2(\numVertices+1))\right).
  \]
\end{lemma}
\begin{proof}
  At every recursive call, return~$0$ if any list is empty.
  Otherwise, apply singleton propagation, again returning~$0$ if a list becomes empty.
  Let $\unfixedVertices$ be the set of vertices whose lists still have two elements, and put $\numUnfixed=|\unfixedVertices|$.
  If $\numUnfixed=0$, the fixed colors give exactly one proper coloring.

  If all vertices in $\unfixedVertices$ have the same list, test whether $\rest\graph\unfixedVertices$ is bipartite.
  If it is not, return~$0$.
  Otherwise, let $\numComponents$ be its number of connected components, including isolated vertices.
  Each component has exactly two proper colorings using its common list.
  Edges to singleton vertices impose no further restriction, since their colors have already been removed from neighboring lists.
  Hence, this branch has exactly $2^{\numComponents}$ colorings.

  Otherwise, partition $\unfixedVertices$ into its at most three list types and choose a largest class $\largestClass$.
  We have $|\largestClass|\geq\numUnfixed/3$ and can choose a vertex $\vertex\in\unfixedVertices\setminus\largestClass$.
  For each $\vertextwo\in\largestClass$, \Cref{lem:two-list-pair} supplies a forbidden pair
  $(\colorone_\vertextwo,\colortwo_\vertextwo)\in\clists(\vertex)\times\clists(\vertextwo)$.
  One of the two possible values at $\vertex$, say $\colorValue$, occurs as $\colorone_\vertextwo$ for at least half of $\largestClass$.
  Thus, assigning $\colorValue$ to $\vertex$ forces at least $\numUnfixed/6$ distinct vertices of $\largestClass$ to take their other list color.
  We explicitly remove the forbidden colors in this branch, then propagate singletons again.
  These additional removals preserve exactly the colorings of the branch, since every removed pair is forbidden in the parent instance.
  For the other branch, we make no assumption other than fixing $\coloring(\vertex)$ to the other possible value. 

  Branch on the two values of $\vertex$ and add the returned counts.
  The branches are disjoint and cover all colorings of the current instance.
  Both branches fix $\vertex$, and the branch assigning $\colorValue$ also fixes the vertices just identified.
  Hence, if $\leafTime(\numUnfixed)$ bounds the number of leaves, we obtain
  \begin{equation}
    \leafTime(\numUnfixed)\leq
      \leafTime(\numUnfixed-1)
      +\leafTime(\floor{5\numUnfixed/6}).
    \label{eq:two-list-recurrence}
  \end{equation}
  We use a nondecreasing bound $\leafTime$ with $\leafTime(0)=1$.
  Expanding the first term repeatedly gives
  \[
    \leafTime(\numUnfixed)
      \leq 1+\numUnfixed\,\leafTime(\floor{5\numUnfixed/6})
      \leq(\numUnfixed+1)\leafTime(\floor{5\numUnfixed/6}).
  \]
  After $\bigO(\log(\numUnfixed+1))$ such reductions, the argument reaches zero, so
  \[
    \leafTime(\numUnfixed)
      \leq(\numUnfixed+1)^{\bigO(\log(\numUnfixed+1))}
      =\exp\!\left(\bigO(\log^2(\numUnfixed+1))\right).
  \]
  
  Every call uses polynomial time in the original graph size.
  All counts are at most $2^{\numVertices}$ and have $\bigO(\numVertices)$ bits.
  The recursion therefore gives the claimed time bound, including exact arithmetic.
\end{proof}

\section{Equivalences of Problem Variants}\label{sec:equivalences}

This section exposes equivalences between the different problem statements.
Throughout this section, let $\colors=\{0,1,2\}$; every list is a subset of \colors.
Write $\code(\graph)$ for the ordinary coloring code, obtained by giving every vertex the full list \colors.
We count colorings with these fixed color names, so two colorings that differ by a permutation of \colors count separately.
The search task returns a proper coloring if one exists and reports failure otherwise.
All reductions below use polynomially many oracle calls and polynomial additional time.

The main observation is that three vertices with prescribed distinct colors let us impose all remaining lists by adding edges.
Choosing these vertices from the input graph preserves the diameter bound.
This might not always be possible, but we will take care of that when applying the lemma.

\begin{lemma}[Encoding lists with three fixed colors]
\label{lem:anchored-lists}
Let \graph have diameter at most two, and suppose every list is nonempty.
Let $\anchorVertex_0,\anchorVertex_1,\anchorVertex_2$ be distinct vertices such that $\clists(\anchorVertex_\colorone)=\{\colorone\}$ for every $\colorone\in\colors$.
In polynomial time one can construct an ordinary graph $\graph'$  %
on the same vertex set, of diameter at most two, such that $\graph'$ is three-colorable if and only if \graph has a proper \clists-coloring.
Any proper coloring of $\graph'$ can be converted in polynomial time into a proper \clists-coloring of \graph.
The exact counts satisfy
\[
   |\code(\graph')|
      =6\,|\code(\graph,\clists)|.
\]
\end{lemma}

\begin{proof}
Start with \graph, add the triangle on $\anchorVertex_0,\anchorVertex_1,\anchorVertex_2$, and add the edge $\{\vertex, \anchorVertex_\colorone\}$ whenever $\colorone\notin\clists(\vertex)$.
No loop is requested, since $\colorone\in\clists(\anchorVertex_\colorone)$.
Repeated edges are retained only once.
The resulting graph $\graph'$ contains \graph on the same vertex set as a subgraph, so every path of length at most two in \graph remains available.
Thus $\graph'$ has diameter at most two.

Call a coloring of $\graph'$ \emph{normalized} if it gives $\anchorVertex_\colorone$ color $\colorone$ for every $\colorone\in\colors$.
Every proper \clists-coloring of \graph is a normalized coloring of $\graph'$: the prescribed colors satisfy the triangle edges, and the lists satisfy every other added edge.
Conversely, a normalized coloring of $\graph'$ respects each list, since the edge $\vertex\anchorVertex_\colorone$ excludes every forbidden color $\colorone$ at $\vertex$.
These two sets of colorings are therefore equal.

In any proper coloring of $\graph'$, the triangle receives three distinct colors.
There is a unique permutation of \colors that makes this coloring normalized.
Normalization proves the decision equivalence and gives the claimed conversion.
Each normalized coloring has exactly six distinct color permutations, because it uses all three colors.
This proves the counting identity.
\end{proof}

\begin{theorem}[Ordinary and list equivalence]
\label{thm:ordinary-list}
On graphs of diameter at most two, ordinary \tcol and fixed-palette \ltcol are polynomial-time Turing equivalent for each of the following tasks: decision, search, and exact counting.
The three tasks satisfy
\begin{align*}
   & \decisionTask\polyEquivalent\listdecisionTask\polyEquivalent\searchTask\polyEquivalent\listsearchTask\\
   & \quad \polyTuring\countingTask\polyEquivalent\listcountingTask.
\end{align*}

Every oracle graph in these reductions has at most as many vertices as the input and has diameter at most two.
\end{theorem}

\begin{proof}
For each task, the reduction from ordinary coloring to list coloring gives every vertex the full list \colors.
It remains to prove the other reductions.
The empty graph has one coloring, namely the empty map, and a graph with one vertex has $|\clists(\vertex)|$ list colorings.
These cases can be solved directly for all three tasks.

We henceforth assume $\numVertices\ge2$.
The diameter promise then makes \graph connected and ensures that it has an edge.

\paragraph{Decision.}
First test for a list coloring using two colors.
For each of the three sets $\paletteSubset\subseteq\colors$ with $|\paletteSubset|=2$, restrict every list to $\clists(\vertex)\cap \paletteSubset$.
If \graph is not bipartite, this restriction has no proper coloring.
Otherwise, connectedness gives exactly two proper colorings with colors in $\paletteSubset$, one for each assignment of the two colors to the bipartition classes.
Check both against the lists.
These tests take polynomial time and cover every coloring that uses fewer than three colors, since a graph with an edge has no one-color coloring.

For colorings using all three colors, enumerate the ordered triples $(\anchorVertex_0,\anchorVertex_1,\anchorVertex_2)$ of distinct vertices.
For each triple, start with the original lists and intersect the list at $\anchorVertex_\colorone$ with $\{\colorone\}$ for every $\colorone\in\colors$.
Discard the triple if any list is empty.
Otherwise apply \Cref{lem:anchored-lists} and ask the ordinary decision oracle whether its graph is three-colorable.
A proper list coloring using all three colors supplies at least one such triple.
Conversely, a positive oracle answer gives a proper list coloring by the lemma.
Accept if a two-color test or an oracle query succeeds.
There are at most $\numVertices(\numVertices-1)(\numVertices-2)$ ordinary queries, all on the original vertex set.

\paragraph{Search.}
An ordinary search oracle suffices in the decision reduction just given.
If a two-color test succeeds, return its coloring.
Otherwise, normalize any coloring returned for a graph from \Cref{lem:anchored-lists} and return the resulting list coloring.
If all tests and queries fail, report that no list coloring exists.
Together with the full-list specialization, this proves the equivalence of the two search versions.

In fact, a list decision oracle already suffices to find a coloring.
First test whether the input has a proper list coloring, and report failure if it does not.
Otherwise scan the vertices.
At a vertex $\vertex$, try the colors in its current list, each time asking whether replacing that list by a singleton leaves a colorable instance.
Keep a color for which the answer is positive and continue.
At least one such color exists, since the current instance has a coloring.
The invariant therefore persists, and after all vertices have singleton lists, their prescribed colors form a proper coloring.
This uses at most $3\numVertices+1$ list decision queries on the original graph.
Replacing each query by the decision reduction above gives $\bigO(\numVertices^4)$ ordinary decision queries, all of diameter at most two and on the original vertex set.
The argument also applies to ordinary search by starting with full lists.
Finally, a search oracle decides its own problem by returning a coloring or reporting failure.

\paragraph{Exact counting.}
An exact counting oracle answers a decision query by testing whether its count is positive.
Combined with the search reduction, this proves $\searchTask\polyTuring\countingTask$ for each version.
We now reduce list counting to ordinary counting.
The triples in the decision reduction may represent a coloring more than once, so we first partition the colorings that use all three colors.
Fix a total order $<$ on $\vertices(\graph)$.
Associate each such coloring with its unique ordered triple $\anchorTriple=(\anchorVertex_0,\anchorVertex_1,\anchorVertex_2)$, where $\anchorVertex_\colorone$ is the first vertex of color $\colorone$.

For each ordered  %
triple $\anchorTriple$, define lists $\clists_{\anchorTriple}$ from the original lists as follows.
For each $\colorone\in\colors$, remove $\colorone$ from every list at a vertex $\vertex<\anchorVertex_\colorone$, and intersect the list at $\anchorVertex_\colorone$ with $\{\colorone\}$.
These restrictions retain exactly the proper list colorings whose first vertices of the three colors are $\anchorVertex_0,\anchorVertex_1,\anchorVertex_2$.
Indeed, they force $\anchorVertex_\colorone$ to have color $\colorone$ and forbid that color at every earlier vertex; every coloring with these first vertices satisfies the restrictions.
Thus the branches are pairwise disjoint and cover all proper list colorings that use three colors.

Let $\anchorTriples$ be the set of ordered triples for which no restricted list is empty.
For $\anchorTriple\in\anchorTriples$, let $\graph_{\anchorTriple}$ be the ordinary graph supplied by \Cref{lem:anchored-lists} for $(\graph,\clists_{\anchorTriple})$.
Write $(\clists\cap \paletteSubset)(\vertex)=\clists(\vertex)\cap \paletteSubset$.
Then
\begin{equation}
\begin{split}
  |\code(\graph,\clists)|
   ={}&\sum_{\substack{\paletteSubset\subseteq\colors\\|\paletteSubset|=2}}
          |\code(\graph,\clists\cap \paletteSubset)|
      +\frac{1}{6}\sum_{\anchorTriple\in\anchorTriples}
          |\code(\graph_{\anchorTriple})|.
\end{split}
\label{eq:ordinary-list-count}
\end{equation}

Every coloring in the first sum uses exactly two colors, so it occurs for exactly one set $\paletteSubset$.
Each summand is computed by the bipartition test above, counting how many of the two orientations respect the lists.
The ordinary counting oracle supplies the terms in the second sum.
Each is divisible by six by \Cref{lem:anchored-lists}.
There are $\bigO(\numVertices^3)$ queries, each graph has \numVertices vertices, and each count has $\bigO(\numVertices)$ bits.
The sum and divisions therefore take polynomial time.
This proves the counting reduction.
\end{proof}

Composing the decision and counting reductions also shows that exact counting reduces in polynomial time to decision for ordinary \tcol if and only if it does for fixed-palette \ltcol, under the diameter-two promise.
The reductions above establish this equivalence of the two questions; they do not establish a reduction from exact counting to decision, however.

\section{Other Applications of Domain Reduction}\label{sec:otherapplications}

In this section, we provide another application of the computable domain reduction technique described by \Cref{thm:domainReduction}, to argue its potential for general usefulness.

A \emph{constraint satisfaction problem} (CSP) consists of variables with finite domains and constraints specifying which assignments are allowed on given subsets of the variables \citep[p.~114]{CZ17CSPgraph}.
After fixing singleton domains, its solutions form a code to which
\Cref{thm:domainReduction} applies whenever we can efficiently find a
nogood on every set of $\scopeSize$ remaining variables.
For each resulting box, keep all original constraints and intersect each variable's domain with the corresponding side of the box.
These restricted instances partition the original solutions.
Thus, the original instance is satisfiable if and only if one of them is, and its solution count is the sum of their counts. %

We want to point out here that this method only allows us to partition a code into a bounded-size set of codes of smaller domains.
It does not by itself give any method to solve these smaller codes.

\subsection{Binary CSPs with Three Values}

For a \emph{binary} CSP, every constraint involves at most two variables.
Let $\alphabet=\{0,1,2\}$, let $\coordinates$ be its variable set, and let $\clists(\coordinate)\subseteq\alphabet$ be the allowed values at $\coordinate$.
For each pair of variables, fix their order and write
\[
  \constraint_{\coordinate\secondCoordinate}\subseteq\alphabet\times\alphabet
\]
for its allowed pairs of values.
Multiple constraints on the same pair can be replaced by their intersection, and an unconstrained pair has the full relation $\alphabet\times\alphabet$.
We keep $\alphabet$ as the domain of every variable and treat
the lists $\clists(\coordinate)$ as separate unary constraints.
The \emph{constraint graph} $\supportGraph$ has these variables as its vertices and an edge for every pair with a nontrivial relation, that is, a relation different from $\alphabet\times\alphabet$ \citep{CZ17CSPgraph}.
Write $\independence(\supportGraph)$ for the maximum size of an independent set in this graph.

\begin{theorem}[Binary CSPs with small independent sets]\label{thm:ternary-binary-csp}
  A binary CSP with three values and $\numCoordinates$ variables can be decided in time
  \[
    \exp\!\left(\bigO(\scopeSize\log^2(\numCoordinates+1))\right)
  \]
  if its constraint graph satisfies $\independence(\supportGraph)<\scopeSize$.
  A solution, if one exists, can be found within the same bound.
\end{theorem}
\begin{proof}
  We may assume $1\leq\scopeSize\leq\numCoordinates$; if $\scopeSize>\numCoordinates$, exhaustive search already meets the claimed bound.
  Every $\scopeSize$-subset $\scope$ contains an edge $\{\coordinate,\secondCoordinate\}$ of the constraint graph.
  Choose a pair $(\colorone,\colortwo)\notin\constraint_{\coordinate\secondCoordinate}$, assign these values to its endpoints, and fill the other coordinates of $\scope$ arbitrarily from $\alphabet$.
  The resulting word violates a constraint and is therefore a nogood.
  Scanning the pairs of variables and their relations gives a polynomial-time nogood oracle.

  Apply \Cref{thm:domainReduction} with $\domain_\coordinate=\alphabet$ at every coordinate, keeping the unary lists as constraints in the code.
  Every output box restricts each variable to at most two values.
  Intersect these values with its original list, reject an empty list, and represent each remaining choice by a Boolean variable or a fixed value.
  For every forbidden pair $(\colorone,\colortwo)$ that remains available at a constrained pair, add
  \[
    \neg\colorLiteral{\coordinate}{\colorone}\ \lor\
    \neg\colorLiteral{\secondCoordinate}{\colortwo}.
  \]

  These clauses express precisely the original binary constraints on the restricted domains, so the resulting \twosat instance can be solved in polynomial time.
  The covering property proves completeness, and every solution found in a box respects all original constraints.
  The number of boxes and their construction time give the stated bound.
\end{proof}

In particular, $\scopeSize\in\bigO(\log\numCoordinates)$ gives the same cubic logarithm in the exponent as the coloring algorithm.
The theorem also applies when the constraint graph is not complete.
The hypothesis here only requires each sufficiently large variable set to contain some forbidden pair.
The bound in \Cref{thm:ternary-binary-csp} also follows by a
straightforward adaptation of the branching arguments for
complete instances in
\cite{FH06fullConstraintSatisfaction,ALS25minCSPCompleteInstances}.
We include this theorem to illustrate how our domain-reduction technique yields the bound with little additional work.

A stronger condition on the relations allows polynomial time.
For fixed $\scopeSize$, the result of
\cite{CCGM11polynomiallyBoundedSearchTree} applies if every
$\scopeSize$-set contains a pair of variables whose relation
excludes at least one tuple from $B\times B$ for every
two-element set $B\subseteq\alphabet$.
Our hypothesis only requires the relation to exclude some
tuple from $\alphabet\times\alphabet$.
For example, the relation
$\alphabet^2\setminus\{(0,0)\}$ satisfies our requirement but
allows every tuple from $\{1,2\}^2$.

\begin{corollary}[A supplied exceptional set]\label{cor:exceptional-core}
  Suppose a set $\exceptionalCore\subseteq\coordinates$ of size $\coreSize$ is supplied such that $\independence(\supportGraph-\exceptionalCore)<\scopeSize$.
  The binary CSP can be decided, and a solution found if one exists, in time
  \[
    3^{\coreSize}\exp\!\left(\bigO(\scopeSize\log^2(\numCoordinates+1))\right).
  \]
\end{corollary}
\begin{proof}
  Enumerate the assignments to $\exceptionalCore$.
  Discard those violating a unary list or a constraint within $\exceptionalCore$.
  Each constraint between $\exceptionalCore$ and a remaining variable becomes a restriction of that variable's list.
  Keep all constraints between remaining variables and apply \Cref{thm:ternary-binary-csp}.
  There are at most $3^{\coreSize}$ assignments, and every original solution agrees with one of them.
\end{proof}

\begin{corollary}[Random constraint graphs]\label{cor:random-support}
  Fix $\edgeProbability\in(0,1)$.
  With probability tending to 1 as $\numCoordinates$ grows, a graph whose edges occur independently with probability $\edgeProbability$ is the constraint graph of only binary CSP instances with three values that can be decided in time
  \[
    \exp\!\left(\bigO_{\edgeProbability}(\log^3(\numCoordinates+1))\right).
  \]
  The same bound holds for finding a solution.
\end{corollary}
\begin{proof}
  Let $\randomGraph(\numCoordinates,\edgeProbability)$ denote this random graph model, and let
  $\scopeSize=\ceil{\densityConstant\log(\numCoordinates+1)}$ for a sufficiently large constant $\densityConstant$ depending only on $\edgeProbability$.
  The union bound gives
  \[
    \probability\bigl[\independence(\supportGraph)\geq\scopeSize\bigr]
    \leq\binom{\numCoordinates}{\scopeSize}
      (1-\edgeProbability)^{\binom{\scopeSize}{2}}=\littleO(1).
  \]
  
  Indeed, the binomial factor is at most $\numCoordinates^{\scopeSize}$, while the negative logarithm of the second factor grows quadratically in $\scopeSize$.
  For a sufficiently large $\densityConstant$, the latter dominates.
  Whenever $\independence(\supportGraph)<\scopeSize$, \Cref{thm:ternary-binary-csp} applies to every choice of relations and unary lists having that constraint graph.
\end{proof}

\section{Conclusion}\label{sec:conclusion}

In this work, we have given the first quasipolynomial algorithm for the \tcol problem on graphs of diameter 2.
While this excludes the possibility of \np-completeness assuming $\np \nsubseteq \qp$, it remains open to find a polynomial-time algorithm or, as a new goal, show a quasipolynomial lower bound.
Our construction is inherently quasipolynomial; even a nogood oracle for all subsets of size 2 would not (immediately) yield a polynomial-time algorithm. 

The domain-reduction theorem separates the construction of nogoods from the translation to the restricted instances.
The binary CSP application shows one way to use this separation beyond coloring.
We believe that this technique can be applied in a variety of settings, and invite other researchers to try applying it to their problem.

\section*{Acknowledgments}

I would like to thank Janosch Fuchs and Walter Unger for introducing me to the problem, and Dennis Komm and Janosch Fuchs for their helpful feedback on this manuscript.

\section*{AI Declaration}\label{sec:AIdeclaration}

The results of this paper were found in large part by generative AI, specifically ChatGPT 5.6.
The writing was done by the human author, but with significant AI assistance (ChatGPT 5.6 and ChatGPT 6) for presentation and figure design.
The final manuscript was fully checked by the human author, who takes full responsibility for the integrity of the paper, including, but not limited to, the correctness and originality of the material, and the bibliography.

We have made our best efforts to distinguish new ideas created by ChatGPT from material it has found during its research or perhaps seen in its training data.
Regarding this, we especially want to acknowledge the existence of a workshop abstract from February 2026 announcing ongoing joint work of Christoph Brause and Dominik Scheder connecting diameter-2 3-colorability with a colorful version of VC dimension \citep{BS26diameterTwoColorfulVCWorkshop}.
To the best of our knowledge, no paper or proof of their results was publicly available at the time of our original submission to STOC, so we could not determine the extent of the overlap.
Following the release of their preprint \citep{ABKS26concurrent} on December 18, 2026, we have added a comparison of the two approaches to the related work section.

If you feel like this paper uses or builds on your work but is not (appropriately) cited, please contact the author.

\newpage

\begingroup
\setlength{\bibitemsep}{3pt plus 1pt minus 2pt}
\printbibliography
\endgroup

\end{document}  
\typeout{get arXiv to do 4 passes: Label(s) may have changed. Rerun}